\documentclass[
    aps,
    prd,
    reprint,
    amsmath,
    amssymb,
    superscriptaddress
]{revtex4-2}

\usepackage{graphicx}
\usepackage{dcolumn}
\usepackage{bm}

\begin{document}

\preprint{APS/123-QED}

\title{\textbf{Hidden-charm molecular pentaquarks: Effects of $a_0(980)$
and $a_1(1260)$ exchanges on binding and strong decays.} 
}%

\author{Hardik Rathod}
 \altaffiliation[Also at ]{Department of Physics, Sardar Vallabhbhai National Institute of Technology.}
\author{Ajay Kumar Rai}%
 \email{Contact author: akr@phy.svnit.ac.in}
\affiliation{%
 Department of Physics, Sardar Vallabhbhai National Institute of Technology, Surat, Gujarat, India.
}%

\date{\today}

\begin{abstract}
We investigate the mass spectra and strong decay properties of
hidden-charm pentaquarks within the hadronic molecular picture.
The masses and binding energies of the $\bar D^{(*)}\Sigma_c^{(*)}$
and $\bar D^{(*)}\Lambda_c$ systems are calculated using the
one-boson-exchange (OBE) model in their allowed isospin sectors
$I=1/2$ and $I=3/2$. The conventional meson-exchange interaction
is extended by incorporating the isovector scalar $a_0(980)$
and axial-vector $a_1(1260)$ mesons. Both monopole and dipole
vertex form factors are employed to examine the sensitivity
of molecular binding to different regularization prescriptions,
with the axial-vector exchange included in the dipole scheme.
The cutoff parameters are constrained by the experimental mass
of the $P_c(4312)$ state. By solving the Schr\"odinger equation,
we obtain several molecular bound-state candidates. Subsequently,
the strong decay widths of these states are investigated within
the quark-interchange model, considering the allowed two-body
hidden-charm and open-charm decay channels. The predicted masses
and binding energies serve as inputs for the decay calculations.
The combined analysis of mass spectra and strong decay properties
provides further insight into the molecular interpretation of
the observed hidden-charm pentaquark states and offers guidance
for the experimental search for their possible molecular partners.

\end{abstract}

\maketitle


\section{\label{sec:introduction}Introduction}

The spectroscopy of exotic hadrons provides an opportunity to
investigate the strong interaction in the nonperturbative regime
of quantum chromodynamics (QCD). Hidden-charm pentaquarks, which
contain a charm--anticharm pair together with three light quarks,
have attracted considerable attention since the LHCb Collaboration
reported the $P_c(4380)^+$ and $P_c(4450)^+$ structures in the
$J/\psi p$ invariant-mass spectrum of the decay
$\Lambda_b^0\to J/\psi K^-p$~\cite{Aaij2015Pc}. In 2019, an analysis
of a larger data sample revealed the narrow $P_c(4312)^+$ state
and resolved the previously observed $P_c(4450)^+$ structure into
two narrow peaks, $P_c(4440)^+$ and $P_c(4457)^+$~\cite{Aaij2019Pc}.
The status of the previously reported broad $P_c(4380)^+$ was
not established by the latter analysis.

The proximity of $P_c(4312)$ to the $\bar D\Sigma_c$ threshold and
of $P_c(4440)$ and $P_c(4457)$ to the $\bar D^{*}\Sigma_c$ threshold
motivates their interpretation as hadronic molecules.
The existence of hidden-charm baryons generated through
meson--baryon interactions had been anticipated before these
observations~\cite{Wu2010HiddenCharm,Yang2012HiddenCharm}.
Nevertheless, compact multiquark structures and alternative
near-threshold dynamics constitute other possible
interpretations~\cite{Maiani2015Pc,FernandezRamirez2019Pc}.
In our previous works, we investigated the mass spectra of
compact singly charmed and singly bottom pentaquarks within
the hypercentral constituent quark model~\cite{Rathod2026Charm,Rathod2026Bottom}.
The present investigation instead focuses on hidden-charm
molecular configurations, for which the mass spectrum and
strong decay properties offer complementary information.

Heavy-quark spin symmetry (HQSS) relates the interactions of
hadronic systems containing heavy quarks. Combining the
anticharmed mesons with the charmed baryons permits seven
$S$-wave spin configurations for each allowed isospin, with
spin-parities $J^P=1/2^-$, $3/2^-$, and $5/2^-$.
The resulting molecular multiplet in the $I=1/2$ sector has
been investigated in effective field theory and coupled-channel
approaches~\cite{Liu2019Multiplet,Du2020Pc}. The identification
of its additional members would provide an important test of
the molecular interpretation and the spin-dependent
meson--baryon interaction.

The one-boson-exchange (OBE) model is widely employed to
investigate the binding of hadronic molecules through
finite-range meson-exchange interactions. Early applications
to hidden-charm pentaquarks and subsequent studies of the
three narrow $P_c$ states have demonstrated its relevance
to molecular spectroscopy~\cite{Chen2015OBE,Chen2019OBE,He2019OBE}.
The approach has also been extended to strange hidden-charm
and other heavy-flavor molecular pentaquarks~\cite{ChenLiu2022OBE,WangLiu2026OBE}.
The treatment of short-range contributions and their
influence on the spin-dependent mass splittings have been
investigated in Refs.~\cite{Liu2021OBE,Yalikun2021OBE,Xu2025OBE}.
Beyond the conventional pion, scalar, and vector exchanges,
Yan \textit{et al.}~\cite{Yan2021Axial} examined the role
of axial-vector mesons in heavy-hadron molecular systems.
Related contact-range descriptions based on the saturation
of couplings by light-meson exchange have also been developed
for heavy-hadron molecules and pentaquarks~\cite{Peng2022Saturation,Yang2025Saturation}.
Together, these investigations motivate the consideration
of additional exchange contributions and a systematic
comparison of regularization prescriptions.

In the present work, we employ two complementary theoretical
approaches: the OBE model to determine the molecular mass
spectrum and the quark-interchange model to evaluate the
strong decay widths. For the mass calculation, we investigate
the $\bar D\Sigma_c$, $\bar D\Sigma_c^{*}$,
$\bar D^{*}\Sigma_c$, and $\bar D^{*}\Sigma_c^{*}$ systems
in both the $I=1/2$ and $I=3/2$ sectors, together with the
$\bar D\Lambda_c$ and $\bar D^{*}\Lambda_c$ systems in the
$I=1/2$ sector. In addition to $\pi$, $\sigma$, $\rho$, and
$\omega$, we consider $\eta$, $a_0(980)$, and $a_1(1260)$
exchanges within a phenomenological framework. The inclusion
of $a_0(980)$ and $a_1(1260)$ exchanges allows us to explore
the significance of the isospin-dependent central and
spin-dependent axial-vector interactions in molecular binding,
respectively. To better understand the binding dynamics of
these molecular systems and assess the sensitivity of the
mass spectrum to the regularization prescription, we employ
both monopole and dipole vertex form factors. In particular,
the dipole extension enables us to incorporate $a_1(1260)$
exchange and examine its role in the formation and binding
of molecular pentaquarks. We consider three benchmark
interactions, with $a_1$ exchange included in one of the
dipole models. The cutoff in each model is fixed by
reproducing the $P_c(4312)$ mass under the $\bar D\Sigma_c$
molecular assignment. The radial Schr\"odinger equation
is solved for each hadron pair, including tensor-induced
partial-wave mixing where applicable, to determine the
binding energies and masses of the molecular candidates.

While the OBE interaction describes the binding of the
constituent hadrons, their rearrangement decays probe the
interaction at the quark level. The quark-interchange
formalism, developed in the context of hadron
scattering~\cite{Barnes1992Interchange}, has been employed
in the study of strong decays of the $Z_c$ and $Z_b$
molecular candidates by Wang \textit{et al.} and
Xiao \textit{et al.}~\cite{Wang2019ZDecays,Xiao2020ZDecays}.
Yang \textit{et al.}~\cite{Yang2021X4630} combined the OBE
and quark-interchange approaches to examine the molecular
interpretation of $X(4630)$. The quark-interchange method
has also been applied to compact tetraquark and pentaquark
systems in Refs.~\cite{Wang2021Tetraquark,An2026TriplyHeavy,AnLi2026Pentaquark}.
In the hidden-charm pentaquark sector, the decay properties
of the $P_c$ states have been investigated using HQSS and
quark interchange~\cite{Sakai2019Decays,Wang2020Interchange,Patel2026OpenCharm},
as well as other theoretical
approaches~\cite{Deng2026Decays,Wang2026Isospin}.
These studies, together with experimental searches in
open-charm final states~\cite{Aaij2024OpenCharm}, motivate
the investigation of a broader range of decay channels.

For the predicted molecular bound states, we calculate the
allowed two-body $S$-wave decays using a quark-interchange
interaction containing color-Coulomb, linear-confinement,
and spin--spin hyperfine terms. We consider the hidden-charm
channels involving charmonium and a nucleon or a $\Delta$
baryon, together with the accessible open-charm channels
involving an anticharmed meson and a charmed baryon. The
masses and binding energies obtained from each OBE model
enter the phase-space factors and the Gaussian approximation
to the relative molecular wave function, respectively.
This procedure connects the mass-spectrum and decay
calculations and enables us to examine how the underlying
binding dynamics influence the partial decay widths in
both isospin sectors. The predicted decay patterns may
provide useful guidance for future experimental searches.

Section~II presents the one-boson-exchange framework for molecular
binding, and Sec.~III describes the quark-interchange formalism for
strong decays. Section~IV discusses the predicted mass spectra, binding energies, and spatial extent of the molecular candidates. Section~V presents their two-body $S$-wave partial widths in hidden-charm and open-charm channels. Section~VI summarizes the main findings and their implications for experimental searches.

\section{\label{sec:level1}One-Boson Exchange Framework}

We describe the interaction of an anticharmed meson with a charmed
sextet baryon through the exchange of light mesons. The channels of interest are $\bar{D}\Sigma_c$, $\bar{D}\Sigma_c^{*}$, $\bar{D}^{*}\Sigma_c$, and $\bar{D}^{*}\Sigma_c^{*}$. Their constituent content, $(\bar c q)(cqq)$, contains a hidden
charm--anticharm pair. We work in the isospin limit and use a static,
nonrelativistic potential. At leading order in heavy-quark spin symmetry,
the exchanged fields act on the light degrees of freedom, while the heavy
spins enter through angular-momentum recoupling.

The full interaction considered here is
\begin{equation}
 \begin{aligned}
 V_{\mathrm{OBE}}^{(\zeta=+1)}
 &=V_\pi+V_\sigma+V_\rho+V_\omega\\
 &\quad+V_\eta+V_{a_0}+V_{a_1}.
 \end{aligned}
 \label{eq:total}
\end{equation}
We study the $\bar{D}^{(*)}\Sigma_c^{(*)}$ and
$\bar{D}^{(*)}\Lambda_c$ interactions within the one-boson-exchange
framework. In the $\bar{D}^{(*)}\Sigma_c^{(*)}$ sector, we include
pseudoscalar ($\pi,\eta$), scalar ($\sigma,a_0$), vector
($\rho,\omega$), and axial-vector ($a_1$) exchanges. In the isolated
$\bar{D}^{(*)}\Lambda_c$ channels, the light diquark in $\Lambda_c$
has spin and isospin zero, so only the central $\sigma$ and $\omega$
terms contribute. We express the potentials in terms of the
light-quark degrees of freedom in the antimeson and the light
diquark in the baryon, using the hidden-charm convention $\zeta=+1$
throughout.

We define the isospin, spin--spin, and tensor operators as
\begin{equation}
\begin{aligned}
\mathcal{I}
 &= \bm{\tau}_1\cdot\bm{T}_2,\\
\mathcal{S}
 &= \bm{\sigma}_{L1}\cdot\bm{S}_{L2},\\
\mathcal{T}(\hat{\bm{r}})
 &= 3(\bm{\sigma}_{L1}\cdot\hat{\bm{r}})
      (\bm{S}_{L2}\cdot\hat{\bm{r}})
      -\mathcal{S}.
\end{aligned}
\label{eq:operators}
\end{equation}
Here $\bm{\sigma}_{L1}=2\bm{s}_{L1}$ and $\bm{S}_{L2}$ act on the antimeson's light spin $1/2$ and the baryon's light spin $1$, respectively. The isospin operators $\bm{\tau}_1=2\bm{t}_1$ and $\bm{T}_2$ give $\langle\mathcal{I}\rangle=-2$ for $I=1/2$ and $+1$ for $I=3/2$. These operators are projected onto the hadronic partial-wave basis.

We use natural units, $\hbar=c=1$. For an exchanged boson $b$, the
form factor at each vertex and the two radial kernels are defined by
\begin{align}
F_b^{(n)}(\bm{q};\Lambda)
&=
\left(
\frac{\Lambda^2-m_b^2}{\Lambda^2+\bm{q}^2}
\right)^n,
\qquad n=1,2,
\label{eq:ff}\\
Y_b^{(n)}(r;\Lambda)
&=
\int\frac{\mathrm{d}^3q}{(2\pi)^3}\,
e^{i\bm{q}\cdot\bm{r}}
\notag\\
&\quad\times
\frac{\left[F_b^{(n)}(\bm{q};\Lambda)\right]^2}
{\bm{q}^2+m_b^2},
\label{eq:Y}\\
T_b^{(n)}(r;\Lambda)
&=
\left(
\frac{\mathrm{d}^2}{\mathrm{d}r^2}
-\frac{1}{r}\frac{\mathrm{d}}{\mathrm{d}r}
\right)
Y_b^{(n)}(r;\Lambda).
\label{eq:T}
\end{align}
We use $n=1$ for monopole and $n=2$ for dipole vertices, giving a regulator exponent $2n$ in the potential. The regulator dependence of $Y_b$ and $T_b$ is implicit.
For $V=\rho,\omega$, we define
\begin{equation}
b_{Vi}=\frac{f_{Vi}}{2M_i}
      =\frac{\kappa_{Vi}g_{Vi}}{2M_i},
\label{eq:magnetic}
\end{equation}
where $i=1,2$ label the antimeson and baryon vertices, and $M_i$ are reference mass scales.

For the hidden-charm channels ($\zeta=+1$), the seven coordinate-space exchange potentials are
\begin{subequations}
\label{eq:seven}
\begin{equation}
\begin{aligned}
V_\pi
&=\frac{g_1g_2}{6f_\pi^2}\mathcal{I}
  \Bigl[
  \bigl(m_\pi^2Y_\pi-\mathcal{D}_\pi\bigr)\mathcal{S}
  \\
&\qquad\qquad+T_\pi\mathcal{T}\Bigr],
\end{aligned}
\label{eq:pi}
\end{equation}
\begin{equation}
\begin{aligned}
V_\sigma
&=-g_{\sigma1}g_{\sigma2}Y_\sigma\mathbf{1},
\end{aligned}
\label{eq:sigma}
\end{equation}
\begin{equation}
\begin{aligned}
V_\rho
&=\mathcal{I}\Bigl\{
  g_{\rho1}g_{\rho2}Y_\rho\mathbf{1}
  \\
&\quad+\frac{g_{\rho1}h_{\rho2}}{2M_2^2}
  T_\rho Q_{L2}(\hat{\mathbf{r}})
  \\
&\quad+\frac{b_{\rho1}b_{\rho2}}{3}
  \Bigl[2\bigl(m_\rho^2Y_\rho-\mathcal{D}_\rho\bigr)
  \mathcal{S}
  \\
&\qquad\qquad-T_\rho\mathcal{T}\Bigr]\Bigr\},
\end{aligned}
\label{eq:rho}
\end{equation}
\begin{equation}
\begin{aligned}
V_\omega
&=g_{\omega1}g_{\omega2}Y_\omega\mathbf{1}
  \\
&\quad+\frac{g_{\omega1}h_{\omega2}}{2M_2^2}
  T_\omega Q_{L2}(\hat{\mathbf{r}})
  \\
&\quad+\frac{b_{\omega1}b_{\omega2}}{3}
  \Bigl[2\bigl(m_\omega^2Y_\omega-\mathcal{D}_\omega\bigr)
  \mathcal{S}
  \\
&\qquad\qquad-T_\omega\mathcal{T}\Bigr],
\end{aligned}
\label{eq:omega}
\end{equation}
\begin{equation}
\begin{aligned}
V_\eta
&=\frac{g_1g_2}{18f_\eta^2}
  \Bigl[
  \bigl(m_\eta^2Y_\eta-\mathcal{D}_\eta\bigr)\mathcal{S}
  \\
&\qquad\qquad+T_\eta\mathcal{T}\Bigr],
\end{aligned}
\label{eq:eta}
\end{equation}
\begin{equation}
\begin{aligned}
V_{a_0}
&=-g_{a_0,1}g_{a_0,2}
  \mathcal{I}Y_{a_0}\mathbf{1},
\end{aligned}
\label{eq:a0}
\end{equation}
\begin{equation}
\begin{aligned}
V_{a_1}
&=\frac{\lambda_1\lambda_2g_1g_2}{6f_\pi^2}
  \mathcal{I}
  \\
&\quad\times
  \Bigl[
  \bigl(-2m_{a_1}^2Y_{a_1}-\mathcal{D}_{a_1}\bigr)
  \mathcal{S}
  \\
&\qquad\qquad+T_{a_1}\mathcal{T}\Bigr].
\end{aligned}
\label{eq:a1}
\end{equation}
\end{subequations}

Here $\mathbf{1}$ is the identity operator. The arguments $(r;\Lambda)$ and the regulator index $n$ are suppressed in $Y_b$, $T_b$, and $\mathcal{D}_b$. The regulated contact kernel $\mathcal{D}_b$ is defined by
\begin{equation}
\begin{aligned}
\mathcal{D}_b^{(n)}(r;\Lambda)
&=\int\frac{\mathrm{d}^3q}{(2\pi)^3}
  e^{i\mathbf{q}\cdot\mathbf{r}}
  \\
&\quad\times
  \bigl[F_b^{(n)}(\mathbf{q};\Lambda)\bigr]^2.
\end{aligned}
\label{eq:contact-kernel}
\end{equation}
\begin{equation}
\nabla^2Y_b^{(n)}
=m_b^2Y_b^{(n)}-\mathcal{D}_b^{(n)}.
\label{eq:kernel-identity}
\end{equation}
It approaches $\delta^{(3)}(\boldsymbol{r})$ in the distributional limit $\Lambda\to\infty$.

For vector exchange, $b_{Vi}=f_{Vi}/(2M_i)$, with $V=\rho,\omega$, and the light-diquark quadrupole operator is
\begin{equation}
Q_{L2}(\hat{\mathbf{r}})
=
\bigl(\mathbf{S}_{L2}\cdot\hat{\mathbf{r}}\bigr)^2
-\frac{1}{3}\mathbf{S}_{L2}^{\,2}.
\label{eq:quadrupole}
\end{equation}
Equation~\eqref{eq:seven} displays the regulated exchange
potentials before contact subtraction. In the benchmark
Hamiltonian, we omit the terms proportional to $\mathcal D_b$
and set $h_{\rho2}=h_{\omega2}=0$, while retaining the
regulated Yukawa and tensor contributions. The functions
$\mathcal D_b$ themselves do not vanish. After this subtraction,
the pion and axial spin--spin Yukawa contributions have
opposite signs for the same spin and isospin matrix elements.
Spin--orbit and recoil corrections are outside the present static model.

\subsection{Pseudoscalar exchange}
\label{sec:pseudoscalar}

The derivative couplings of pion and eta fields to the light degrees of freedom generate spin--spin and tensor
interactions. We define
\begin{equation}
\mathcal{Q}(\mathbf{q})
=(\boldsymbol{\sigma}_{L1}\cdot\mathbf{q})
 (\mathbf{S}_{L2}\cdot\mathbf{q}).
\label{eq:momentum-spin}
\end{equation}
Before regularization and contact subtraction, the
momentum-space potentials are
\begin{align}
\widetilde{V}_\pi(\mathbf{q})
&=-\frac{g_1g_2}{2f_\pi^2}\,\mathcal{I}
  \frac{\mathcal{Q}(\mathbf{q})}
       {\mathbf{q}^2+m_\pi^2},
\label{eq:piq}\\
\widetilde{V}_\eta(\mathbf{q})
&=-\frac{g_1g_2}{6f_\eta^2}
  \frac{\mathcal{Q}(\mathbf{q})}
       {\mathbf{q}^2+m_\eta^2}.
\label{eq:etaq}
\end{align}
For the dimensionless axial coupling of the antimeson, we use
$g_1=0.60$, consistent with the value extracted from the measured
$D^{*+}$ width~\cite{Ahmed2001CLEO,Anastassov2002CLEO}.
For the sextet baryon, we adopt $g_2=0.84$ from the lattice-QCD
determination in the static heavy-quark limit~\cite{Detmold2012Axial}. We use $f_\pi=132\,\mathrm{MeV}$ in the pion
vertex~\cite{Casalbuoni1993} and take
$f_\eta=150\,\mathrm{MeV}$ as an effective input for
$\eta$ exchange. The masses entering the exchange
propagators are $m_\pi=138\,\mathrm{MeV}$ and
$m_\eta=548.8\,\mathrm{MeV}$.
The eta interaction uses the same axial couplings,
with the flavor factor $1/3$ replacing the pion
isospin factor $\mathcal{I}$.

Fourier transformation with the vertex form factors
gives Eqs.~\eqref{eq:pi} and~\eqref{eq:eta}.
The functions $\mathcal{D}_\pi$ and $\mathcal{D}_\eta$
represent the regulated delta contributions to the
spin--spin interaction. Their regulator-induced
smearing can distort the finite-range potential,
particularly the long-range pion force. The regulated Yukawa and tensor terms are retained, including the tensor-induced partial-wave mixing.

\subsection{Scalar exchange}
\label{sec:scalar}

At leading order, scalar exchange produces a
spin-independent central interaction. Before
regularization, the momentum-space potentials are
\begin{align}
\widetilde{V}_\sigma(\mathbf{q})
&=-\frac{g_{\sigma1}g_{\sigma2}}
        {\mathbf{q}^2+m_\sigma^2}\,\mathbf{1},
\label{eq:sigmaq}\\
\widetilde{V}_{a_0}(\mathbf{q})
&=-\frac{g_{a_0,1}g_{a_0,2}}
        {\mathbf{q}^2+m_{a_0}^2}\,
  \mathcal{I}\,\mathbf{1}.
\label{eq:a0q}
\end{align}
The sigma describes effective isoscalar attraction,
whereas $a_0$ exchange carries the isospin operator
$\mathcal{I}$. We use a fixed effective sigma mass,
which need not coincide with the pole mass of
the broad $f_0(500)$ resonance~\cite{PDG2024}.

For the $\sigma$ coupling, we use the linear sigma model
normalization~\cite{GellMannLevy1960},
\begin{equation}
g_{\sigma NN}=\frac{\sqrt{2}M_N}{f_\pi},
\label{eq:sigma-nucleon}
\end{equation}
where $M_N$ is the nucleon mass and $f_\pi=132\,\mathrm{MeV}$
in our convention. We assume that the scalar source couples
additively to the light quarks, with one in the antimeson and two
in the sextet baryon~\cite{Peng2021Pcs4459}. This gives
$g_{\sigma1}=g_{\sigma NN}/3$ and $g_{\sigma2}=2g_{\sigma1}$.
Using the light-quark counting prescription of Ref.~\cite{Liu2021OBE},
we adopt the rounded values $g_{\sigma1}=3.4$ for the antimeson
and $g_{\sigma2}=6.8$ for the sextet baryon.

Chiral quark models provide a precedent for using
a common quark coupling to the scalar
nonet~\cite{Li2001}.
Motivated by this construction, we assume equal
effective nonstrange couplings,
$g_{a_0q}=g_{\sigma q}$.
With $m_{a_0}=980\,\mathrm{MeV}$, our matching gives
\begin{equation}
\begin{aligned}
g_{a_0,1}&=g_{a_0q}=g_{\sigma q}=3.4,\\
g_{a_0,2}&=2g_{a_0q}=6.8.
\end{aligned}
\label{eq:a0-match}
\end{equation}
The baryon factor follows from
$\boldsymbol{\tau}_{q_1}+\boldsymbol{\tau}_{q_2}
=2\mathbf{T}_2$ and is already included in
$g_{a_0,2}$.

Including the vertex form factors and Fourier
transforming gives Eqs.~\eqref{eq:sigma}
and~\eqref{eq:a0}, with no explicit contact or
tensor terms at this order.
For $I=1/2$, $\langle\mathcal{I}\rangle=-2$,
so the adopted positive couplings make
$a_0$ exchange repulsive.
Its contribution is retained in the
$\bar{D}\Sigma_c$ cutoff fit whenever
$a_0$ exchange is included.

\subsection{Vector exchange}
\label{sec:vector}

The $\rho$ and $\omega$ exchanges contain electric, magnetic, and quadrupole interactions. Before regularization, their momentum-space potentials are
\begin{equation}
\begin{aligned}
\widetilde{V}_V(\mathbf{q})
&=\frac{\mathcal{C}_V}{\mathbf{q}^2+m_V^2}
  \Bigl[g_{V1}g_{V2}\mathbf{1}
       -b_{V1}b_{V2}\mathcal{K}(\mathbf{q})\\
&\qquad
       -\frac{g_{V1}h_{V2}}{2M_2^2}\,
        \mathbf{q}^2 Q_{L2}(\hat{\mathbf{q}})
  \Bigr],
\end{aligned}
\label{eq:vectorq}
\end{equation}
where $V=\rho,\omega$, $\mathcal{C}_\rho=\mathcal{I}$, and $\mathcal{C}_\omega=1$ for $\zeta=+1$. The
magnetic operator is
\begin{equation}
\begin{aligned}
\mathcal{K}(\mathbf{q})
&=(\boldsymbol{\sigma}_{L1}\times\mathbf{q})
  \cdot(\mathbf{S}_{L2}\times\mathbf{q})\\
&=\mathbf{q}^2\mathcal{S}-\mathcal{Q}(\mathbf{q}),
\end{aligned}
\label{eq:cross-identity}
\end{equation}
with $b_{Vi}=\kappa_{Vi}g_{Vi}/(2M_i)$.

We adopt the numerical inputs
\begin{equation}
\begin{aligned}
g_{\rho1}=g_{\omega1}&=2.6,\\
g_{\rho2}=g_{\omega2}&=5.8,\\
\kappa_{\rho1}=\kappa_{\omega1}&=2.3,\\
\kappa_{\rho2}=\kappa_{\omega2}&=1.7,\\
M_1=M_2&=0.940\,\mathrm{GeV}.
\end{aligned}
\label{eq:vector-inputs}
\end{equation}
The meson couplings are benchmark values motivated
by the heavy-meson effective-Lagrangian analysis
of Ref.~\cite{Casalbuoni1993}.
For the baryon electric vertex, vector-meson
dominance~\cite{Sakurai1960} and light-quark charge
matching give $g_{\rho2}=2g_\rho$, with
$g_\rho\simeq2.9$.
The baryon magnetic coupling is estimated by
matching to the lattice result
$\mu(\Sigma_c^{++})=1.499(202)\,\mu_N$
of Ref.~\cite{Can2014}, neglecting the heavy-quark
magnetic contribution.
The $\rho$--$\omega$ coupling relations assume
flavor symmetry and the OZI rule.

We set $h_{\rho2}=h_{\omega2}=0$, neglecting the intrinsic
electric quadrupole couplings of the sextet baryon~\cite{Liu2021OBE}.
After regularization, we subtract the explicit contact terms
using the same prescription as in the pseudoscalar sector.
We retain the finite-range Yukawa and magnetic tensor terms
for both monopole and dipole form factors.
\subsection{Axial-vector exchange}
\label{sec:axial}

We incorporate $a_1$ exchange through the effective
isovector axial current~\cite{Yan2021Axial},
\begin{equation}
\boldsymbol{\nabla}\pi^a
\longrightarrow
\boldsymbol{\nabla}\pi^a
+\lambda_i m_{a_1}\mathbf{a}_1^a,
\label{eq:axial-current}
\end{equation}
where $i=1,2$ denotes the antimeson and baryon
vertices, respectively.
We assume that both hadrons couple to the same
effective current, giving
$\lambda_1=\lambda_2=\lambda=f_{a_1}/f_\pi$,
where $f_{a_1}$ is the axial-meson decay constant.
Their different responses remain encoded in
$g_1$, $g_2$, and the corresponding spin--isospin
operators. Extending this common-current
prescription to the baryon light diquark is
an additional model assumption.

Before regularization, the potential for
$\zeta=+1$ is
\begin{equation}
\begin{aligned}
\widetilde{V}_{a_1}(\mathbf{q})
&=-\frac{\lambda_1\lambda_2g_1g_2}{2f_\pi^2}
  \mathcal{I}\\
&\quad\times
  \frac{m_{a_1}^2\mathcal{S}
        +\mathcal{Q}(\mathbf{q})}
       {\mathbf{q}^2+m_{a_1}^2},
\end{aligned}
\label{eq:a1q}
\end{equation}
with $g_1$ and $g_2$ the pion axial couplings
defined previously.

For the benchmark calculation, we use
\begin{equation}
m_{a_1}=1.230\,\mathrm{GeV},
\qquad \lambda_1=\lambda_2=1.8,
\label{eq:a1-inputs}
\end{equation}
corresponding to the central value of the estimate
$\lambda=1.8\pm0.3$~\cite{Yan2021Axial}.

For a radial kernel, the derivative spin operator
satisfies
\begin{equation}
\begin{aligned}
&(\boldsymbol{\sigma}_{L1}\cdot\boldsymbol{\nabla})
 (\mathbf S_{L2}\cdot\boldsymbol{\nabla})Y_{a_1}\\
&\qquad=\frac{1}{3}
 \left[
 (\nabla^2Y_{a_1})\mathcal S
 +T_{a_1}\mathcal T
 \right].
\end{aligned}
\label{eq:a1-derivative}
\end{equation}
Under Fourier transformation,
$q_iq_j$ becomes $-\partial_i\partial_j$.
Consequently, the two numerator terms in
Eq.~\eqref{eq:a1q} give the spin--spin radial
combination
\begin{equation}
\begin{aligned}
m_{a_1}^2Y_{a_1}
-\frac{1}{3}\nabla^2Y_{a_1}
&=\frac{2}{3}m_{a_1}^2Y_{a_1}
 +\frac{1}{3}\mathcal D_{a_1},
\end{aligned}
\label{eq:a1-central-decomposition}
\end{equation}
where we used
$\nabla^2Y_{a_1}
=m_{a_1}^2Y_{a_1}-\mathcal D_{a_1}$.
Combining this result with the overall negative
prefactor in Eq.~\eqref{eq:a1q} produces the
bracketed spin--spin term
$(-2m_{a_1}^2Y_{a_1}-\mathcal D_{a_1})\mathcal S$
and the tensor term $+T_{a_1}\mathcal T$
in Eq.~\eqref{eq:a1}.
These relations hold for either regulator power.
The explicit $\mathcal D_{a_1}$ contribution is
subtracted in the numerical calculation according
to the prescription stated after
Eq.~\eqref{eq:quadrupole}.

\subsection{Regularization}
\label{sec:regularization}

We account for the finite size of the interacting
hadrons through the vertex form factors defined
in Eq.~\eqref{eq:ff}~\cite{Yan2021Axial}.
The choices $n=1$ and $n=2$ correspond to monopole
and dipole vertices, respectively.
Since each exchange contains two vertices, the
momentum-space potential is multiplied by
$[F_b^{(n)}]^2$.
The regulator modifies the radial functions,
while the spin--isospin operator structures
remain unchanged.

Writing $A_b=\Lambda^2-m_b^2$, the regulated
Yukawa kernels are
\begin{align}
Y_b^{(1)}(r;\Lambda)
&=\frac{e^{-m_b r}-e^{-\Lambda r}}{4\pi r}
  -\frac{A_b}{8\pi\Lambda}e^{-\Lambda r},
\label{eq:Ymono}\\
Y_b^{(2)}(r;\Lambda)
&=Y_b^{(1)}(r;\Lambda)
\nonumber\\
&\quad
-\frac{A_b^2}{32\pi\Lambda^3}
 (1+\Lambda r)e^{-\Lambda r}
\nonumber\\
&\quad
-\frac{A_b^3}{192\pi\Lambda^5}
 (3+3\Lambda r+\Lambda^2r^2)e^{-\Lambda r}.
\label{eq:Ydipole}
\end{align}
The tensor kernels follow from
Eq.~\eqref{eq:T}.
Both kernels retain their complete regulator
dependence when the previously specified
contact subtraction is applied.

Within each model, we use a common cutoff for
both hadronic vertices and all active exchanges.
We restrict the fit to
\begin{equation}
\Lambda>\max_{b\,\mathrm{active}}m_b,
\label{eq:cutoff-domain}
\end{equation}
so that the regulator contributions decay
faster than the physical Yukawa tail.
This is the adopted domain of the multipolar
regulator~\cite{Yan2021Axial}.
The exchanged bosons are represented by
fixed-mass propagators, with the inputs listed
in Table~\ref{tab:masses}.

\begin{table}[t]
\centering
\caption{Masses of exchanged bosons}
\label{tab:masses}
\begin{ruledtabular}
\begin{tabular}{lc}
Boson & $m_b\;(\mathrm{MeV})$\\
\hline
$\pi$    & 138\\
$\sigma$ & 600\\
$\rho$   & 770\\
$\omega$ & 780\\
$\eta$   & 548.8\\
$a_0$    & 980\\
$a_1$    & 1230\\
\end{tabular}
\end{ruledtabular}
\end{table}

\subsection{Bound-state equation and cutoff calibration}
\label{sec:calibration}

For each isolated hadron pair, we solve the reduced
radial Schr\"odinger equation,
\begin{equation}
\begin{aligned}
-u_\alpha''(r)
&+\frac{L_\alpha(L_\alpha+1)}{r^2}u_\alpha(r)\\
&+2\mu\sum_\beta V_{\alpha\beta}^{IJ}(r)u_\beta(r)
=-\gamma^2u_\alpha(r),
\end{aligned}
\label{eq:schrodinger}
\end{equation}
where $\mu=M_A M_B/(M_A+M_B)$ is the reduced mass,
and $\alpha,\beta$ label the allowed $S$, $D$, and
$G$ components. The binding energy is
$B=\gamma^2/(2\mu)>0$, and the molecular mass is
$M_{\mathrm{mol}}=M_A+M_B-B$.
The potential matrix is obtained by projecting the
contact-subtracted interaction onto the spin--angular
basis defined in Appendix~\ref{app:partial-waves}.

The reduced radial amplitudes $u_\alpha(r)$ multiply
orthonormal spin--angular states, where $\alpha$
labels the allowed orbital and spin configurations.
They satisfy $u_\alpha(0)=0$ and
$u_\alpha(r)\to0$ as $r\to\infty$, with normalization
\begin{equation}
\sum_\alpha\int_0^\infty
|u_\alpha(r)|^2\,\mathrm{d}r=1.
\label{eq:radial-normalization}
\end{equation}
After integrating over angles and summing over spin
projections, the orbital probabilities reduce to
\begin{equation}
P_L=100\sum_{\alpha:L_\alpha=L}
\int_0^\infty |u_\alpha(r)|^2\,\mathrm{d}r.
\label{eq:orbital-probabilities}
\end{equation}
The sum includes all spin configurations with the
same $L$; their orthonormality requires no additional
spin multiplicity factor. For the retained
$S$-, $D$-, and $G$-wave components,
$L=0,2,4$, respectively. 

For the isospin-symmetric calculation, we use the rounded
constituent masses $m_{\bar D}=1867\,\mathrm{MeV}$,
$m_{\bar D^*}=2009\,\mathrm{MeV}$,
$m_{\Sigma_c}=2454\,\mathrm{MeV}$, and
$m_{\Sigma_c^*}=2518\,\mathrm{MeV}$, using the PDG
charge-state masses as reference~\cite{PDG2024}.

The cutoff is fitted separately for each model in the isolated
$\bar{D}\Sigma_c$ channel with $I=1/2$ and $J^P=1/2^-$.
We use the measured central mass of $P_c(4312)$ as the
calibration input~\cite{Aaij2019Pc}. The fitting condition is
\begin{equation}
M_{\bar{D}}+M_{\Sigma_c}+E_{\mathrm{cal}}(\Lambda)
=4311.9\,\mathrm{MeV},
\label{eq:cutoff-fit}
\end{equation}
where $E_{\mathrm{cal}}(\Lambda)$ is the bound-state energy
relative to the adopted $\bar{D}\Sigma_c$ threshold of
$4321.0\,\mathrm{MeV}$. The fit therefore gives
$E_{\mathrm{cal}}=-9.1\,\mathrm{MeV}$, corresponding to a
binding energy of $B=9.1\,\mathrm{MeV}$. The fitted cutoff
is then held fixed for the remaining molecular channels
within each model.

We define three benchmark models, denoted by I, II, and III
throughout this work. All three include $\pi$, $\sigma$, $\rho$,
$\omega$, $\eta$, and $a_0$ exchange. Model~I uses a monopole
form factor, while models~II and III use a dipole form factor.
Only model~III includes the additional $a_1$ exchange.

The fitted cutoffs are listed in Table~\ref{tab:models}.
Models~II and III yield the same cutoff because the diagonal
$a_1$ contribution vanishes in the isolated $\bar{D}\Sigma_c$
calibration channel. This equality need not hold in a fit
that includes transitions between different hadron pairs.
The displayed cutoff digits are given for reproducibility.

\begin{table*}[t]
\centering
\caption{Benchmark models and cutoffs fitted separately to the
isolated $\bar{D}\Sigma_c$ calibration channel with $I=1/2$ and
$J^P=1/2^-$ at the $P_c(4312)$ input mass of $4311.9\,\mathrm{MeV}$.
The form-factor type refers to each vertex.}
\label{tab:models}
\begin{ruledtabular}
\begin{tabular}{cllr}
Model & Vertex form factor & Active exchanges
& $\Lambda\;(\mathrm{MeV})$ \\
\hline
I   & Monopole & $\pi,\sigma,\rho,\omega,\eta,a_0$     & 1197.501 \\
II  & Dipole   & $\pi,\sigma,\rho,\omega,\eta,a_0$     & 1870.362 \\
III & Dipole   & $\pi,\sigma,\rho,\omega,\eta,a_0,a_1$ & 1870.362 \\
\end{tabular}
\end{ruledtabular}
\end{table*}

\section{Strong decays by quark interchange}
\label{dec:sec}

\subsection{From a bound level to a two-body amplitude}
\label{dec:match}

In a hidden charm pentaquark molecule, the $\bar c$ can bind to
the $c$ to form charmonium or to a light quark from the baryon to form
an outgoing anticharmed meson. We calculate the transition
amplitude at first Born order.

Let $\nu$ specify the mass model, isolated pair $AB$, isospin $I$,
spin-parity $J^P$, and bound-level index, with $A$ anti-meson and
$B$ Baryon. Denote the final meson and baryon by $C$ and $D$. In the parent rest
frame their momenta are $\mathbf k$ and $-\mathbf k$. The initial
meson has relative momentum $\mathbf p$. For the $S$-wave decay fold
we take $\psi_\nu(\mathbf p)=R_\nu(p)/\sqrt{4\pi}$, where $p=|\mathbf p|$
and~\cite{Wang2020Interchange}
\begin{align}
 R_\nu(p)&=\frac{2\,e^{-p^2/(2\beta_\nu^2)}}
                 {\pi^{1/4}\beta_\nu^{3/2}},
 &\int_0^\infty dp\,p^2|R_\nu(p)|^2&=1, \label{dec:gauss}\\
 \beta_\nu&=\sqrt{3\mu_{AB}B_\nu},&
 \mu_{AB}&=\frac{M_A M_B}{M_A+M_B}.
 \label{dec:binding-width}
\end{align}
Here $B_\nu=M_A+M_B-M_\nu>0$. Tensor mixing enters the decay
calculation through $B_\nu$. The decay amplitude uses the Gaussian
$S$ wave and omits the molecular $D$- and $G$-wave components.

For $z=\hat{\mathbf p}\cdot\hat{\mathbf k}$, let
$\mathcal V^J_{CD,AB}(k,p,z)$ be the matrix element between the two
hadron pairs, coupled to $J$. The reduced amplitude for incident and
outgoing orbital momenta zero is
\begin{equation}
 T_{00}^{J}(k)=\int_0^\infty dp\,p^2 R_\nu(p)
             \int_{-1}^{1} dz\,\mathcal V^J_{CD,AB}(k,p,z).
 \label{dec:fold}
\end{equation}
The internal wavefunctions entering $\mathcal V^J_{CD,AB}$ describe
quarks inside the four hadrons. Their momentum scales are specified
independently of $\beta_\nu$ in Appendix~\ref{dec:appspace}.

\subsection{Pair interaction and rearrangement}
\label{dec:op}

\begin{figure*}
    \centering
    \includegraphics[
        width=\textwidth,
        height=0.875\textheight,
        keepaspectratio
    ]{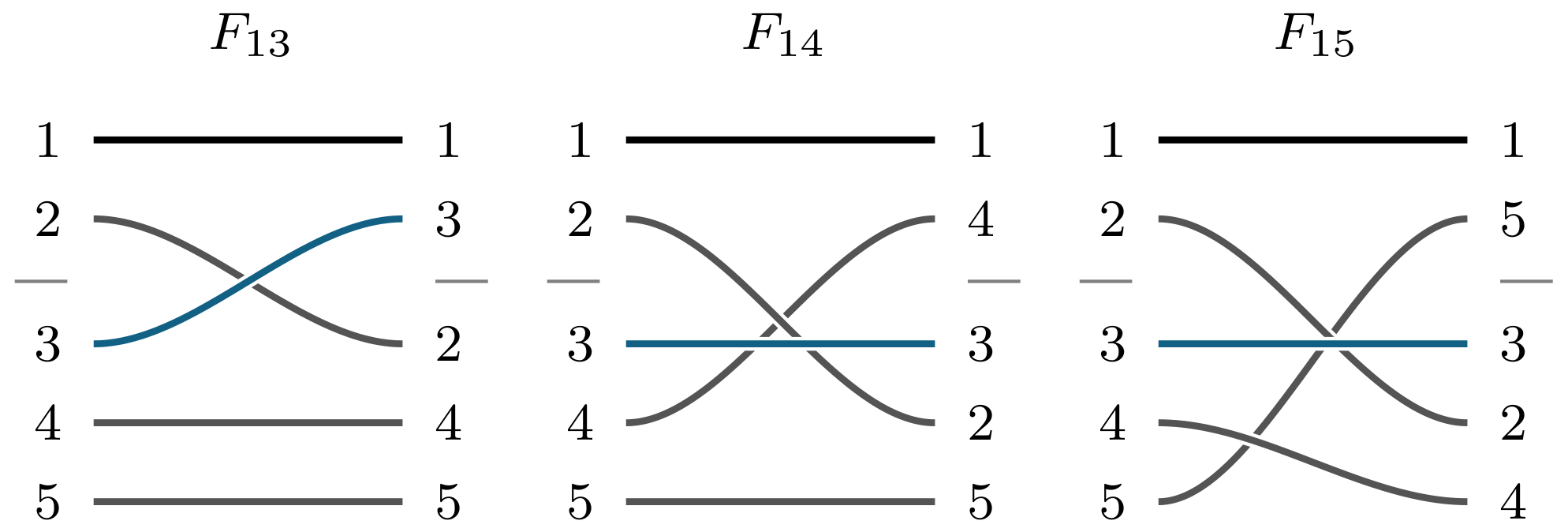}
    \caption{%
        \label{dec:figtop}%
        Constituent lines for the three rearrangements. In each panel
        the numbers follow quarks from the incident pair (left) to the
        outgoing pair (right). The upper two slots form the meson.
        Each partition admits several choices of interacting pair.%
    }
\end{figure*}

Label the five constituents $(1,2,3,4,5)=(\bar c,q,c,q,q)$, where
$q=u,d$ and $m_u=m_d=m_q$. The initial color singlets occupy slots
$(12)(345)$. In Fig.~\ref{dec:figtop} the final singlets are
$F_{13}=(13)(245)$ for hidden charm, and $F_{14}=(14)(325)$ or
$F_{15}=(15)(324)$ for open charm. The order inside each baryon
fixes the phase of its antisymmetric color tensor.

For momentum $\mathbf q$ transferred from constituent $j$ to $i$,
the transition operator in the decay calculation is
\begin{align}
 V_{ij}(\mathbf q)&=\mathbf t_i\cdot\mathbf t_j
 \big[v_{\rm C}^{ij}(q)+v_{\rm L}(q)
      +v_{\rm H}^{ij}(q)\,\mathbf s_i\cdot\mathbf s_j\big],
 \label{dec:operator}\\
 v_{\rm C}^{ij}(q)&=\frac{4\pi\alpha_{ij}}{q^2},\qquad
 v_{\rm L}(q)=6\pi b\,\mathrm{Fp}\frac{1}{q^4},\nonumber\\
 v_{\rm H}^{ij}(q)&=-\frac{8\pi\alpha_{ij}}{3m_i m_j}
                      e^{-q^2/(4\tau^2)} .
 \label{dec:kernels}
\end{align}
Here $q=|\mathbf q|$, $m_i$ and $\mathbf s_i$ are the constituent
mass and spin, $t^a=\lambda^a/2$ are the quark color generators,
and $t^a_{\bar q}=-(t^a)^*$ for an antiquark. The three radial
kernels give Coulomb exchange, linear confinement with string
tension $b$, and a hyperfine term with smearing scale $\tau$. Following the constituent interaction
in Refs.~\cite{Wang2020Interchange}, we use
\begin{equation}
 \alpha_{ij}=
 \frac{12\pi}{(33-2n_f)\ln[10+(m_i+m_j)^2/\Lambda_\alpha^2]} .
 \label{dec:alpha}
\end{equation}
The numerical inputs are $m_q=0.334$ GeV, $m_c=m_{\bar c}=1.776$ GeV,
$b=0.18$ GeV$^2$, $\tau=0.897$ GeV, $n_f=4$, and
$\Lambda_\alpha=0.31$ GeV.

A prior diagram connects constituents in different incident hadrons.
A post diagram connects constituents in different outgoing hadrons.
For a final partition $F_{1t}$, write $\mathcal P_{r,t}$ for the pairs
in representation $r$ (prior or post). Every prior set is
$(13,14,15,23,24,25)$. The post sets in our ordering are
\begin{align}
 \mathcal P_{{\rm po},3}&=(12,14,15,32,34,35),\nonumber\\
 \mathcal P_{{\rm po},4}&=(13,12,15,43,42,45),\nonumber\\
 \mathcal P_{{\rm po},5}&=(13,12,14,53,52,54).
 \label{dec:openpairs}
\end{align}
Reversing an ordered pair reverses the dummy transfer $\mathbf q$.
Table~\ref{dec:colorstab} gives $c_{ij}^{(t)}$, the matrix element of
$\mathbf t_i\cdot\mathbf t_j$ between the initial and final color
singlets. The color factors apply to all spins and both isospins.

\begin{table}[tbp]
\caption{Elementary color matrix elements $c_{ij}^{(t)}$ in the
singlet phases of Fig.~\ref{dec:figtop}. The pair occurs once in
each representation that contains it. A dash marks a pair internal
to a hadron in both representations.}
\label{dec:colorstab}
\begin{ruledtabular}
\begin{tabular}{c r r r}
Pair $ij$ & Hidden $F_{13}$ & Open $F_{14}$ & Open $F_{15}$\\\hline
12 & $-\tfrac{4}{9}$ & $-\tfrac{4}{9}$ & $\tfrac{4}{9}$\\
13 & $-\tfrac{4}{9}$ & $\tfrac{2}{9}$  & $-\tfrac{2}{9}$\\
14 & $\tfrac{2}{9}$  & $-\tfrac{4}{9}$ & $-\tfrac{2}{9}$\\
15 & $\tfrac{2}{9}$  & $\tfrac{2}{9}$  & $\tfrac{4}{9}$\\
23 & $\tfrac{4}{9}$  & $-\tfrac{2}{9}$ & $\tfrac{2}{9}$\\
24 & $-\tfrac{2}{9}$ & $\tfrac{4}{9}$  & $\tfrac{2}{9}$\\
25 & $-\tfrac{2}{9}$ & $-\tfrac{2}{9}$ & $-\tfrac{4}{9}$\\
34 & $-\tfrac{2}{9}$ & $-\tfrac{2}{9}$ & ---\\
35 & $-\tfrac{2}{9}$ & --- & $\tfrac{2}{9}$\\
45 & --- & $-\tfrac{2}{9}$ & $\tfrac{2}{9}$\\
\end{tabular}
\end{ruledtabular}
\end{table}

For $X={\rm C,L,H}$, let $\mathcal I^{(t)}_{ij,X}$ denote the
spatial matrix element of $v_X$, and $K^{(t)}_{ij,X}$ the product
of color and the matrix element in spin and flavor space. The
interaction is the identity in spin space for C and L and
$\mathbf s_i\cdot\mathbf s_j$ for H. We evaluate the spatial and
spin--flavor factors in Appendices~\ref{dec:appspace} and
\ref{dec:appspin}, respectively. In Eq.~\eqref{dec:fold} the kernel is
\begin{equation}
 \mathcal V^J_{CD,AB}
 =\sum_t\frac{w_t}{2}\sum_{r={\rm pr,po}}
     \sum_{ij\in\mathcal P_{r,t}}\sum_{X={\rm C,L,H}}
              K^{(t)}_{ij,X}\,\mathcal I^{(t)}_{ij,X}.
 \label{dec:sum}
\end{equation}
The factor $1/2$ averages the prior and post amplitudes. Hidden charm
has $t=3$ and $w_3=1$. Open charm has $t=4,5$ and
$(w_4,w_5)=(1,-1)/\sqrt2$ from the antisymmetrized asymptotic
two-clustering state. All contributions add
coherently. Appendix~\ref{dec:apptables} specifies the
weights included in the tabulated coefficients.

\subsection{Channel selection and phase space}
\label{dec:widths}

For a channel with masses $M_C,M_D$ and $M_\nu>M_C+M_D$, define
\begin{align}
 k&=\frac{\sqrt{[M_\nu^2-(M_C+M_D)^2][M_\nu^2-(M_C-M_D)^2]}}
             {2M_\nu},\nonumber\\
 E_C&=\sqrt{M_C^2+k^2},\qquad E_D=\sqrt{M_D^2+k^2}.
 \label{dec:kin}
\end{align}
Parity requires an even final orbital angular momentum $\ell$.
At $\ell=0$, the daughter spins $s_C,s_D$ must couple to $J$.
Table~\ref{dec:channels} lists the allowed parent quantum numbers
and the thresholds tested against each model mass $M_\nu$.

\begin{table}[tbp]
\caption{Two-body thresholds $M_C+M_D$ and the allowed parent
isospin $I$ and spin $J$ for $S$-wave decays. Parent parity is negative.}
\label{dec:channels}
\begin{ruledtabular}
\begin{tabular}{l r c l}
Final $CD$ & Threshold (MeV) & $I$ & $J$\\\hline
$\eta_c p$           &3922.172&$\tfrac12$          &$\tfrac12$\\
$J/\psi\,p$          &4035.172&$\tfrac12$          &$\tfrac12,\tfrac32$\\
$\eta_c\Delta^+$     &4215.900&$\tfrac32$          &$\tfrac32$\\
$J/\psi\,\Delta^+$   &4328.900&$\tfrac32$          &$\tfrac12,\tfrac32,\tfrac52$\\\hline
$\bar D\Lambda_c$    &4153.460&$\tfrac12$          &$\tfrac12$\\
$\bar D^*\Lambda_c$  &4295.460&$\tfrac12$          &$\tfrac12,\tfrac32$\\
$\bar D\Sigma_c$     &4321.000&$\tfrac12,\tfrac32$ &$\tfrac12$\\
$\bar D\Sigma_c^*$   &4385.000&$\tfrac12,\tfrac32$ &$\tfrac32$\\
$\bar D^*\Sigma_c$   &4463.000&$\tfrac12,\tfrac32$ &$\tfrac12,\tfrac32$\\
$\bar D^*\Sigma_c^*$ &4527.000&$\tfrac12,\tfrac32$ &$\tfrac12,\tfrac32,\tfrac52$\\
\end{tabular}
\end{ruledtabular}
\end{table}

We use the antimeson and sextet-baryon masses of
Sec.~\ref{sec:level1}. The other daughter masses (in MeV) are
$M_p=938.272$, $M_{\eta_c}=2983.9$, $M_{J/\psi}=3096.9$,
and $M_{\Lambda_c}=2286.46$. We treat the $\Delta^+$ as stable with
$M_{\Delta^+}=1232$ MeV.

For relativistically normalized external hadrons, denote the
invariant amplitude by $\mathcal M_{M m_C m_D}$, with $M,m_C,m_D$
the parent and daughter spin projections. With the radial convention
of Eq.~\eqref{dec:fold}, its $S$-wave component reads
\begin{align}
 \mathcal M_{M m_C m_D}
 &=-\sqrt{\frac{(2M_\nu)(2E_C)(2E_D)}{2\pi}}\,
       T_{00}^{J}(k) \nonumber\\[-2pt]
 &\qquad{}\times Y_{00}(\hat{\mathbf k})\,
       \langle s_Cm_C,s_Dm_D|JM\rangle .
 \label{dec:amplitude}
\end{align}
Integrating $|Y_{00}|^2$ and summing the squared spin-coupling
coefficients gives unity after the initial-spin average. The partial
width is~\cite{Wang2019ZDecays}
\begin{equation}
 \Gamma_{\nu\to CD}^{(\ell=0)}
   =\frac{k E_C E_D}{(2\pi)^3 M_\nu}\,
                  \big|T_{00}^{J}(k)\big|^2 .
 \label{dec:width}
\end{equation}
The proton widths refer to one initial charge component. Open-charm
and $\Delta^+$ widths use normalized isospin states
(Appendix~\ref{dec:appspin}).

\section{Mass spectra and binding energies}
\label{sec:mass-results}

We begin with the hidden-charm molecular mass spectrum obtained
from the three OBE models in Table~\ref{tab:models}. With the
cutoffs fixed by the $P_c(4312)$ mass, we examine which of the
remaining channels support bound states and how far their masses
lie below the corresponding thresholds. Comparing models~I and II
shows the sensitivity of the spectrum to the choice of vertex
form factor after refitting the cutoff, while comparing models~II
and III isolates the effect of $a_1$ exchange at a common dipole
cutoff.

\subsection{Effects of $a_0$ and $a_1$ exchange on the radial potentials}

\begin{figure*}
    \centering
    \includegraphics[
        width=\textwidth,
        height=0.875\textheight,
        keepaspectratio
    ]{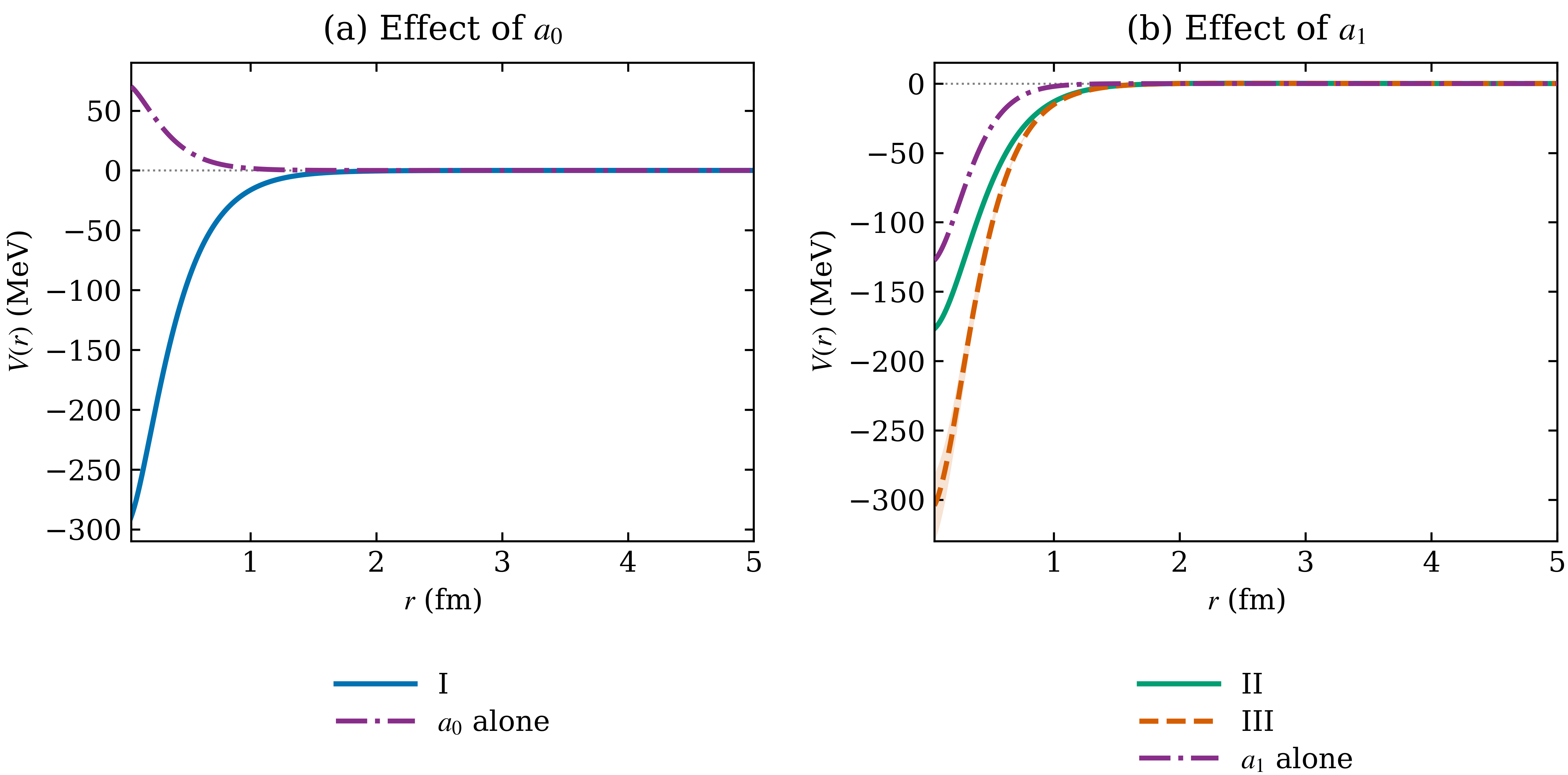}
    \caption{%
        \label{fig:pc-mass-potential}%
        Diagonal $\langle{}^2S_{1/2}|V(r)|{}^2S_{1/2}\rangle$
        matrix elements for $I=1/2$. (a)~The model~I $\bar D\Sigma_c$
        potential and its repulsive $a_0$ term. (b)~The $\bar D^*\Sigma_c$
        potentials in models~II and III at the same dipole cutoff, with
        their difference given by the attractive $a_1$ contribution in
        this spin channel. Shaded bands on the totals propagate the
        statistical calibration interval. The isolated exchange curves
        are evaluated at the central fitted cutoffs.%
    }
\end{figure*}

Figure~\ref{fig:pc-mass-potential} shows the diagonal $S$-wave potential
in two representative $I=1/2$, $J^P=1/2^-$ channels. In panel~(a), the
$a_0$ curve lies above zero: the isovector scalar term is repulsive
in $\bar D\Sigma_c$, despite the net attraction of model~I.
The scalar term weakens the central attraction at short distances
without introducing an explicit spin dependence. Since all three models
include $a_0$, panel~(a) identifies its contribution within model~I;
it does not compare two independently fitted spectra with and without
the scalar exchange.

In panel~(b), the $\bar D^*$ light spin makes the diagonal axial
interaction possible. Adding $a_1$ makes the total dipole potential
more attractive at short distances. The two curves approach one
another at larger separations as the axial contribution falls off.
The sign of the $a_1$ spin--spin term depends on $J$: it attracts the
$1/2^-$ $S$ wave shown here and repels the $3/2^-$ $S$ wave of the
same $I=1/2$ pair. The baryon axial coupling in model~III is a
phenomenological extension of the mesonic axial-current
interaction~\cite{Yan2021Axial}. The depth of a diagonal curve is not
itself a binding energy; the kinetic term and the off-diagonal
tensor couplings enter the eigenvalue calculation as well.

\subsection{Assignments of the observed peaks}

\begin{figure*}
    \centering
    \includegraphics[
        width=\textwidth,
        height=0.875\textheight,
        keepaspectratio
    ]{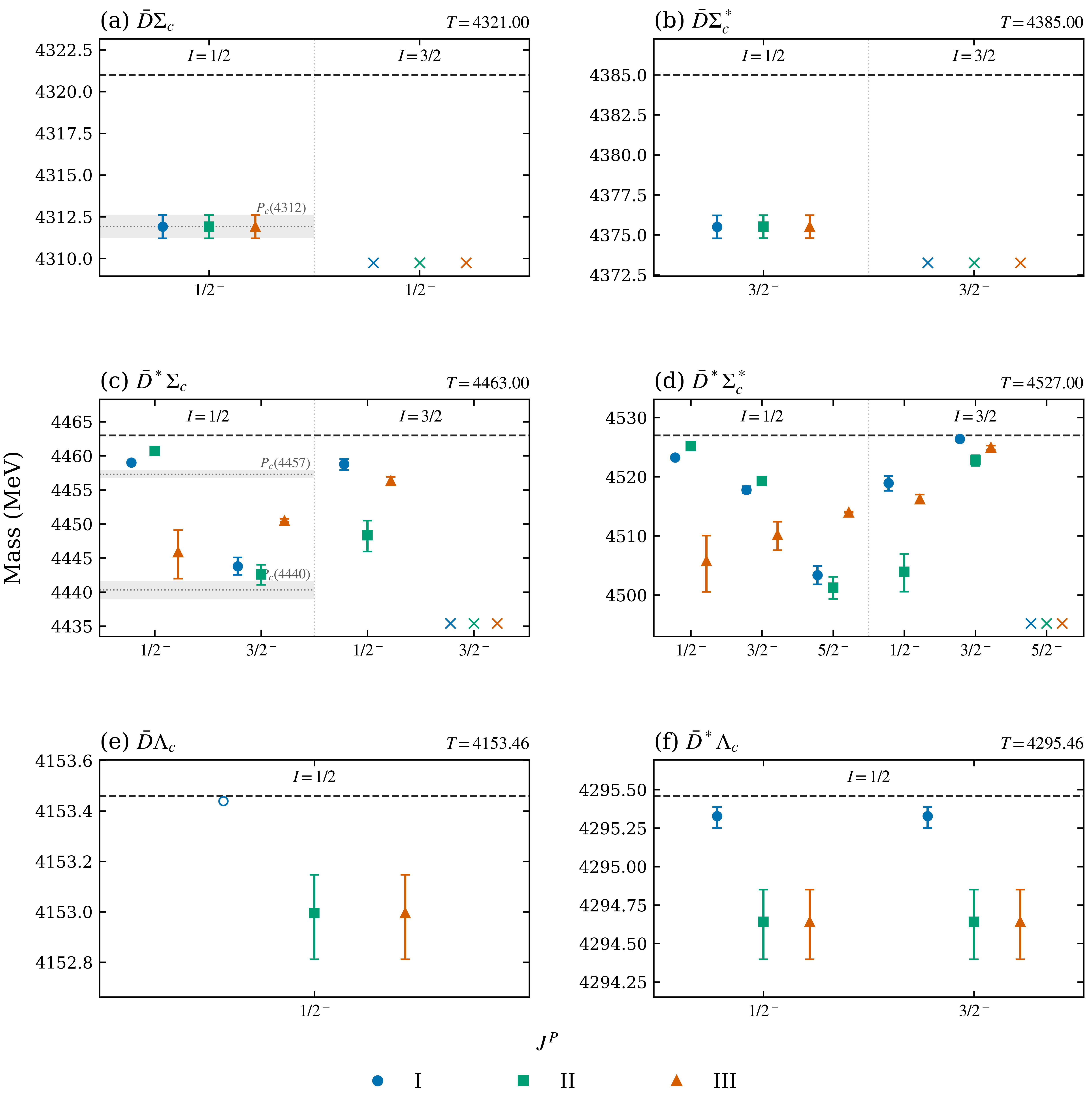}
    \caption{%
        \label{fig:pc-mass-spectrum}%
        Masses of the isolated molecular channels. Panels~(a)--(d)
        show $\bar D\Sigma_c$, $\bar D\Sigma_c^*$, $\bar D^*\Sigma_c$, and
        $\bar D^*\Sigma_c^*$ for both isospins. The $\bar D^{(*)}\Lambda_c$
        channels in panels~(e) and (f) have $I=1/2$ only. Circles, squares,
        and triangles denote I, II, and III. Dashed lines show the
        thresholds; gray bands show the LHCb statistical mass
        intervals~\cite{Aaij2019Pc}. The $I=1/2$ level in panel~(a) is the
        calibration input. Vertical error bars show propagated statistical
        shifts; the hollow symbol in panel~(e) marks an incomplete interval.
        Crosses denote unbound channels and their heights do not represent
        masses.%
    }
\end{figure*}

Table~\ref{tab:pc-mass-results} gives the masses and binding energies,
and Fig.~\ref{fig:pc-mass-spectrum} shows their distances from the
corresponding thresholds. The vertical distance from a central marker
to the dashed line is the binding relative to that panel's hadron pair.
The dashed lines use the thresholds of the isospin-symmetric model. The gray bands in panels~(a) and (c) give the measured LHCb masses with statistical
errors only; their horizontal extent does not assign a spin. Our
error bars are obtained by sampling $4311.9\pm0.7$~MeV, refitting
the cutoff, and solving again. Shifts of different levels from the
same refit are correlated, and at fixed $T$ one has
$\delta B=-\delta M$.

\begin{table*}[tp]
\caption{Masses $M$ and binding energies $B$ in models~I--III;
all entries, including the thresholds $T$, are in MeV. Errors
propagate only the statistical uncertainty of the $P_c(4312)$ fit
input. A dash denotes no bound solution at the physical mass and
central cutoff. A dagger marks a central bound state that becomes
unbound for part of the sampled statistical interval; no two-sided
error is assigned.}
\label{tab:pc-mass-results}
\centering
\small
\setlength{\tabcolsep}{3pt}
\renewcommand{\arraystretch}{1.13}
\begin{ruledtabular}
\begin{tabular}{lcr cc cc cc}
Hadron pair & $J^P$ & $T$
 & \multicolumn{2}{c}{Model I} & \multicolumn{2}{c}{Model II}
 & \multicolumn{2}{c}{Model III} \\
 & & & $M$ & $B$ & $M$ & $B$ & $M$ & $B$ \\
\hline
\multicolumn{9}{l}{$I=1/2$} \\
$\bar D\Sigma_c$ (fit) & $1/2^-$ & 4321.00
  & $4311.90\pm0.70$ & $9.10\pm0.70$ & $4311.90\pm0.70$ & $9.10\pm0.70$ & $4311.90\pm0.70$ & $9.10\pm0.70$ \\
$\bar D\Sigma_c^*$ & $3/2^-$ & 4385.00
  & $4375.50\pm0.72$ & $9.50\pm0.72$ & $4375.51\pm0.72$ & $9.49\pm0.72$ & $4375.51\pm0.72$ & $9.49\pm0.72$ \\
$\bar D^*\Sigma_c$ & $1/2^-$ & 4463.00
  & $4459.00^{+0.30}_{-0.29}$ & $4.00^{+0.29}_{-0.30}$ & $4460.67^{+0.18}_{-0.16}$ & $2.33^{+0.16}_{-0.18}$ & $4445.85^{+3.25}_{-3.89}$ & $17.15^{+3.89}_{-3.25}$ \\
$\bar D^*\Sigma_c$ & $3/2^-$ & 4463.00
  & $4443.80^{+1.27}_{-1.29}$ & $19.20^{+1.29}_{-1.27}$ & $4442.57^{+1.46}_{-1.49}$ & $20.43^{+1.49}_{-1.46}$ & $4450.46^{+0.27}_{-0.19}$ & $12.54^{+0.19}_{-0.27}$ \\
$\bar D^*\Sigma_c^*$ & $1/2^-$ & 4527.00
  & $4523.23^{+0.27}_{-0.25}$ & $3.77^{+0.25}_{-0.27}$ & $4525.21^{+0.13}_{-0.12}$ & $1.79^{+0.12}_{-0.13}$ & $4505.76^{+4.30}_{-5.22}$ & $21.24^{+5.22}_{-4.30}$ \\
$\bar D^*\Sigma_c^*$ & $3/2^-$ & 4527.00
  & $4517.77^{+0.62}_{-0.61}$ & $9.23^{+0.61}_{-0.62}$ & $4519.27^{+0.54}_{-0.53}$ & $7.73^{+0.53}_{-0.54}$ & $4510.14^{+2.25}_{-2.57}$ & $16.86^{+2.57}_{-2.25}$ \\
$\bar D^*\Sigma_c^*$ & $5/2^-$ & 4527.00
  & $4503.37^{+1.53}_{-1.56}$ & $23.63^{+1.56}_{-1.53}$ & $4501.23^{+1.82}_{-1.88}$ & $25.77^{+1.88}_{-1.82}$ & $4513.97^{+0.15}_{-0.03}$ & $13.03^{+0.03}_{-0.15}$ \\
$\bar D\Lambda_c$ & $1/2^-$ & 4153.46
  & $4153.44^{\dagger}$ & $0.02^{\dagger}$ & $4153.00^{+0.15}_{-0.18}$ & $0.46^{+0.18}_{-0.15}$ & $4153.00^{+0.15}_{-0.18}$ & $0.46^{+0.18}_{-0.15}$ \\
$\bar D^*\Lambda_c$ & $1/2^-$ & 4295.46
  & $4295.33^{+0.06}_{-0.08}$ & $0.13^{+0.08}_{-0.06}$ & $4294.64^{+0.21}_{-0.24}$ & $0.82^{+0.24}_{-0.21}$ & $4294.64^{+0.21}_{-0.24}$ & $0.82^{+0.24}_{-0.21}$ \\
$\bar D^*\Lambda_c$ & $3/2^-$ & 4295.46
  & $4295.33^{+0.06}_{-0.08}$ & $0.13^{+0.08}_{-0.06}$ & $4294.64^{+0.21}_{-0.24}$ & $0.82^{+0.24}_{-0.21}$ & $4294.64^{+0.21}_{-0.24}$ & $0.82^{+0.24}_{-0.21}$ \\
\hline
\multicolumn{9}{l}{$I=3/2$} \\
$\bar D\Sigma_c$ & $1/2^-$ & 4321.00
  & \multicolumn{2}{c}{---} & \multicolumn{2}{c}{---} & \multicolumn{2}{c}{---} \\
$\bar D\Sigma_c^*$ & $3/2^-$ & 4385.00
  & \multicolumn{2}{c}{---} & \multicolumn{2}{c}{---} & \multicolumn{2}{c}{---} \\
$\bar D^*\Sigma_c$ & $1/2^-$ & 4463.00
  & $4458.76^{+0.75}_{-0.85}$ & $4.24^{+0.85}_{-0.75}$ & $4448.34^{+2.14}_{-2.40}$ & $14.66^{+2.40}_{-2.14}$ & $4456.31^{+0.60}_{-0.58}$ & $6.69^{+0.58}_{-0.60}$ \\
$\bar D^*\Sigma_c$ & $3/2^-$ & 4463.00
  & \multicolumn{2}{c}{---} & \multicolumn{2}{c}{---} & \multicolumn{2}{c}{---} \\
$\bar D^*\Sigma_c^*$ & $1/2^-$ & 4527.00
  & $4518.93^{+1.18}_{-1.32}$ & $8.07^{+1.32}_{-1.18}$ & $4503.93^{+3.03}_{-3.38}$ & $23.07^{+3.38}_{-3.03}$ & $4516.21^{+0.76}_{-0.71}$ & $10.79^{+0.71}_{-0.76}$ \\
$\bar D^*\Sigma_c^*$ & $3/2^-$ & 4527.00
  & $4526.39^{+0.19}_{-0.23}$ & $0.61^{+0.23}_{-0.19}$ & $4522.79^{+0.82}_{-0.94}$ & $4.21^{+0.94}_{-0.82}$ & $4524.93^{+0.34}_{-0.37}$ & $2.07^{+0.37}_{-0.34}$ \\
$\bar D^*\Sigma_c^*$ & $5/2^-$ & 4527.00
  & \multicolumn{2}{c}{---} & \multicolumn{2}{c}{---} & \multicolumn{2}{c}{---} \\
\end{tabular}
\end{ruledtabular}
\end{table*}

\subsubsection{$P_c(4312)$.}
The lowest of the three narrow peaks lies below the
$\bar D\Sigma_c$ threshold. We assign it to the $I=1/2$
$S$-wave $\bar D\Sigma_c$ channel. Coupling a $0^-$ meson to a
$1/2^+$ baryon in an $S$ wave gives $J^P=1/2^-$. The coincidence of
all three markers in Fig.~\ref{fig:pc-mass-spectrum}(a) is the result
of using this assignment in the calibration. It is not a separate
prediction of the mass or a measurement of the spin or pole sheet.
Coupled-channel fits have also found a state dominated by
$\bar D\Sigma_c$ with these quantum numbers~\cite{Du2020Pc,Xiao2019HQSS}.

\subsubsection{$P_c(4440)$.}
We identify the lower member of the $I=1/2$ $\bar D^*\Sigma_c$
doublet with this peak in our preferred ordering. In models~I and II,
it is the $J^P=3/2^-$ state, at $4443.80$ and $4442.57$~MeV,
respectively, compared with the LHCb value
$4440.3\pm1.3$~MeV~\cite{Aaij2019Pc}. At the adopted
threshold of $4463.00$~MeV, these levels are bound by about
$19$--$20$~MeV. Their deeper binding distinguishes this candidate
from the shallower $P_c(4457)$, even though both are associated with
the same hadron pair.

\subsubsection{$P_c(4457)$.}
We associate the higher peak with the $I=1/2$, $J^P=1/2^-$ member
in models~I and II. Their masses, $4459.00$ and $4460.67$~MeV,
respectively, lie just below the adopted threshold and above the
LHCb central mass, $4457.3\pm0.6$~MeV~\cite{Aaij2019Pc}.
In models~I and II, the $3/2^-$ level lies $15.20$ and
$18.10$~MeV below the $1/2^-$ level, respectively. Both splittings
are close to the measured peak separation of
$17.0$~MeV~\cite{Aaij2019Pc,PDG2024}. The calculated
ordering gives the $3/2^-$ assignment for $P_c(4440)$ and the
$1/2^-$ assignment for $P_c(4457)$ in these two models.

The deeper $I=1/2$, $3/2^-$ state is consistent with the
spin dependence of pion exchange discussed by Karliner and
Rosner~\cite{KarlinerRosner2015}; their proposal predated the
resolution of the two narrow peaks. Uchino \textit{et al.}
included pion-induced box transitions in a hidden-gauge calculation
and obtained mixed $\bar D\Sigma_c$--$\bar D^*\Sigma_c$ levels
with $J^P=1/2^-$~\cite{UchinoLiangOset2016}. Such transitions
between different hadron pairs are absent from the present spectrum.
Yamaguchi \textit{et al.} and the pionful fit of Du \textit{et al.}
obtained the same peak ordering as I and II~\cite{Yamaguchi2020Pc,Du2020Pc}.
In the published calculation of Yamaguchi \textit{et al.}, the mass
ordering was attributed mainly to coupling to compact five-quark
configurations, while the pion tensor force was important for the
widths.

With $a_1$ in model~III, the $1/2^-$ state moves down to
$4445.85$~MeV and the $3/2^-$ state moves up to $4450.46$~MeV.
The resulting signed separation is $+4.61^{+3.71}_{-2.98}$~MeV,
obtained by subtracting the two masses within each common
statistical refit. The reversed ordering has precedent in other
coupled-channel models~\cite{Xiao2019HQSS,HeChen2019}, but both
central levels now lie between the measured peak centers and
their separation is too small to favor III on the mass comparison.

In the $I=3/2$ sector there is also a $J^P=1/2^-$
$\bar D^*\Sigma_c$ level, at $4456.31$~MeV in model~III. Its
proximity to $P_c(4457)$ merits comparison with the isoquartet
proposal of Peng \textit{et al.}~\cite{Peng2023Iso}.
In exact isospin, however, a pure $I=3/2$ state cannot decay to
$J/\psi\,p$; an assignment to the observed peak would require
isospin breaking or mixing, which the present mass calculation
does not include. An isospin-allowed $J/\psi\,\Delta$ final state
and the charge partners would offer independent tests of the
isoquartet interpretation.

\subsubsection{The 4380-MeV region.}
All three models predict an $I=1/2$, $J^P=3/2^-$
$\bar D\Sigma_c^*$ level at $4375.50$--$4375.51$~MeV, about
$9.5$~MeV below threshold. With a spin-zero antimeson, replacing
$\Sigma_c$ by $\Sigma_c^*$ leaves the diagonal central force
unchanged within each model; the slightly larger reduced mass
accounts for the additional binding relative to the calibration
state. The predicted mass is near the broad $P_c(4380)$ structure
reported in 2015~\cite{Aaij2015Pc}, but the 2019 LHCb
mass-spectrum fits could neither confirm nor exclude that broad
component~\cite{Aaij2019Pc}. Coupled-channel calculations instead
indicate a possible \emph{narrow} $3/2^-$ pole dominated by
$\bar D\Sigma_c^*$ in the same region~\cite{Du2020Pc,Xiao2019HQSS}.
Our result supports this channel as a search target. The
bound-state calculation by itself gives no width and cannot
identify the narrow candidate with the original broad structure.
The separate $4337$-MeV candidate reported in
$B_s^0\to J/\psi\,p\bar p$~\cite{Aaij2022Pc4337} has no close
counterpart among our physical bound levels.

Near-threshold photoproduction provides a complementary test.
GlueX found no evidence for the three narrow peaks and set
model-dependent upper limits on their $J/\psi\,p$ branching
fractions~\cite{GlueX2019Pc}. Those limits depend on the assumed
production and spin amplitudes. They do not settle the spin ordering,
but they motivate comparing hidden-charm and open-charm decay
channels rather than inferring the structure from masses alone.

\subsection{Higher spin partners and other unconfirmed levels}

The three $I=1/2$ $\bar D^*\Sigma_c^*$ levels in
Fig.~\ref{fig:pc-mass-spectrum}(d) are higher in mass than the
$\bar D^*\Sigma_c$ doublet and remain below their own
$4527.00$-MeV threshold. Across the three models, the central masses
span $4505.76$--$4525.21$~MeV for $J^P=1/2^-$,
$4510.14$--$4519.27$~MeV for $3/2^-$, and
$4501.23$--$4513.97$~MeV for $5/2^-$. These are spin partners
at a higher hadron threshold, not radial excitations of the
observed peaks. No established experimental state is identified
with this triplet. Related partners appear in heavy-quark-spin
symmetric coupled-channel calculations~\cite{Xiao2019HQSS,Du2020Pc}.
Our models I and II place $5/2^-$ lowest, then $3/2^-$ and
$1/2^-$. Model~III reverses the order: the respective bindings for
increasing spin are $21.24$, $16.86$, and $13.03$~MeV. The
$5/2^-$ member cannot decay to $J/\psi\,p$ in an $S$ wave, since the
two final spins can give at most $3/2$ in that wave. A weak signal
in that channel would therefore not, by itself, exclude this partner.

In addition to the $I=3/2$ $\bar D^*\Sigma_c$ level discussed
above, the $\bar D^*\Sigma_c^*$ channels with $J^P=1/2^-,3/2^-$
bind in all three central fits. The latter binds by only
$0.61$--$4.21$~MeV. With the isovector factor changing from $-2$
to $+1$ between the two isospins, the axial contribution can affect
otherwise identical spin channels in opposite ways. In particular,
the $I=3/2$, $1/2^-$ $\bar D^*\Sigma_c$ state loses binding when
going from II to III, whereas the $I=1/2$ state gains binding.
The $\bar D^{(*)}\Lambda_c$ levels in panels~(e) and (f) are
separate shallow predictions, less than $1$~MeV below their
thresholds. Their existence as physical poles, as for the
isoquartet partners, requires testing the effect of charge
thresholds and couplings to other channels.

\subsection{Binding and spatial extent}

\begin{figure*}
    \centering
    \includegraphics[
        width=\textwidth,
        height=0.875\textheight,
        keepaspectratio
    ]{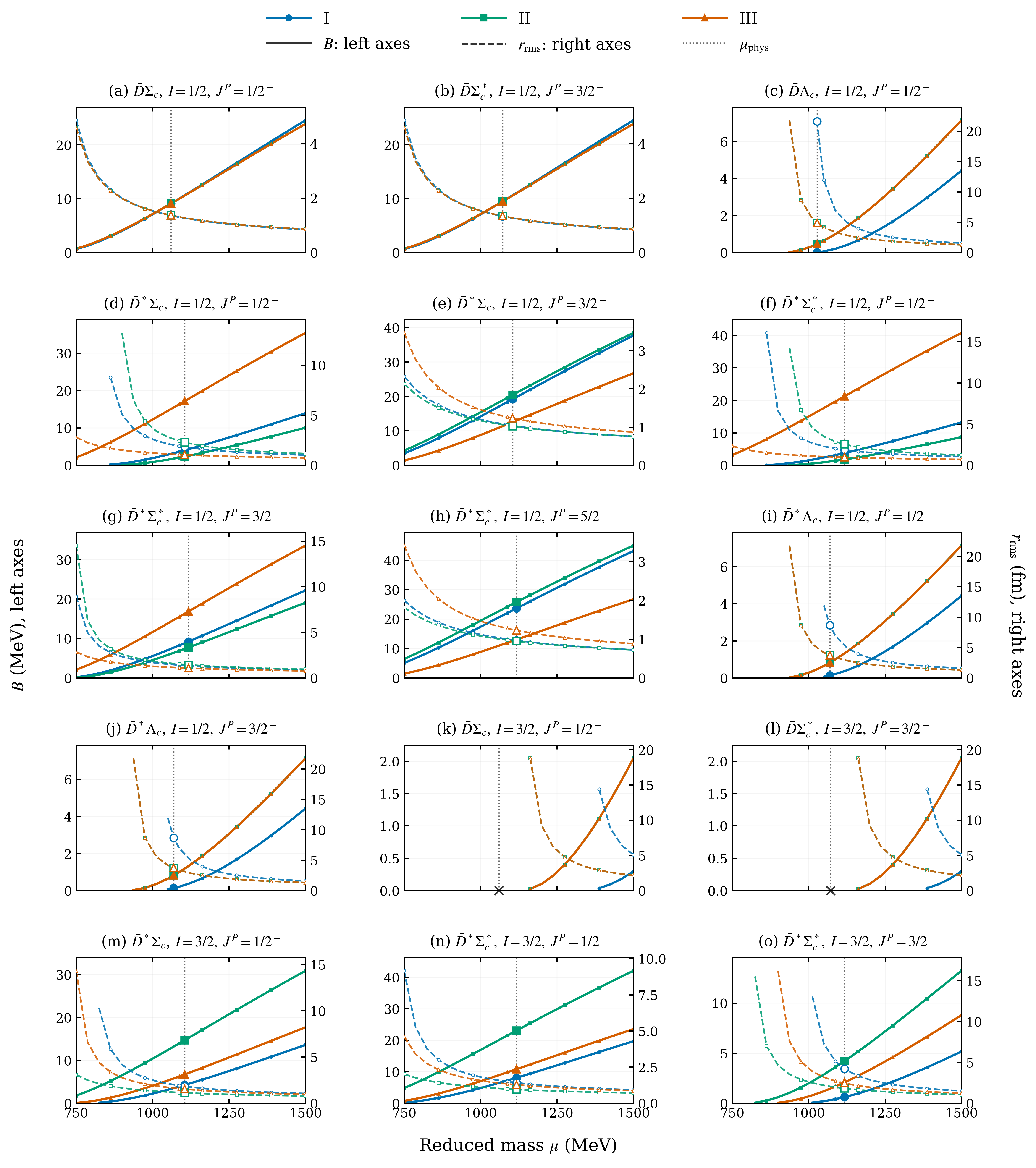}
    \caption{%
        \label{fig:pc-mass-radius}%
        Binding energy $B$ (solid, left axes) and rms interhadron
        separation $r_{\rm rms}$ (dashed, right axes) versus reduced mass
        at fixed potential. Large filled and open markers identify $B$
        and $r_{\rm rms}$ at the physical reduced mass (dotted line); a
        cross indicates no bound solution there. The curves are drawn only
        where a bound solution exists. Fifteen channels bind somewhere in
        the scan, of which thirteen bind at their physical reduced masses.
        A crossing of a binding curve with a radius curve has no physical
        significance because they use different axes.%
    }
\end{figure*}

Figure~\ref{fig:pc-mass-radius} explains why states that lie below
threshold can still differ substantially in their spatial extent.
We vary only the reduced mass $\mu$ in the kinetic and centrifugal
terms, holding the potential and fitted cutoff fixed. The scan is
inspired by fixed-interaction studies of heavy-hadron
molecules~\cite{Liu2018Xi}. The dotted vertical line identifies the
physical reduced mass in each panel. The solid curves give $B$ and
the dashed curves the root-mean-square interhadron separation,
$r_{\rm rms}=\sqrt{\langle r^2\rangle}$. Increasing $\mu$ reduces the
kinetic cost of localization, allowing the system to bind more
deeply and contract. Near threshold the opposite behavior is
pronounced: for an $S$-wave tail the inverse length
$\kappa=\sqrt{2\mu B}$ becomes small, extending the wavefunction
beyond the range of the interaction.

The calibrated level and the $\bar D\Sigma_c^*$ partner in
panels~(a) and (b) both have radii near $1.3$--$1.4$~fm.
The $\bar D^*\Sigma_c$ doublet in panels~(d) and (e) illustrates
a different effect: at the \emph{same} physical reduced mass,
adding $a_1$ contracts the $1/2^-$ state from $2.29$ to $1.05$~fm
and expands the $3/2^-$ state from $1.02$ to $1.23$~fm.
Thus the changes in the radii follow the redistribution of
binding between the spin partners in the mass plot. In contrast,
the extremely shallow model~I $\bar D\Lambda_c$ solution in
panel~(c) has $B\simeq0.021$~MeV and $r_{\rm rms}\simeq21.6$~fm;
it disappears for part of the statistical refits. The two dipole
models give $B\simeq0.46$~MeV and $r_{\rm rms}\simeq4.89$~fm for
the same pair. These extended states are consequently much more
sensitive to small changes in the potential or threshold.

Panels~(k) and (l) show why the scan contains more channels
than bind at the physical masses: the $I=3/2$ $\bar D\Sigma_c$
and $\bar D\Sigma_c^*$ configurations bind only when $\mu$ is
raised above its physical value. They are not extra predictions
of physical bound states. The $I=3/2$ $\bar D^*\Sigma_c$
($3/2^-$) and $\bar D^*\Sigma_c^*$ ($5/2^-$) do not bind anywhere
in the sampled $750$--$1500$-MeV interval and are omitted from
this figure. In the physical spectrum the $\bar D\Sigma_c^*$
partner is the most stable new prediction across the three fits,
whereas the spin orderings of the $\bar D^*\Sigma_c$ doublet and
$\bar D^*\Sigma_c^*$ triplet provide the clearest tests of the
spin-dependent interaction.

\section{Strong decay widths}
\label{sec:pc-decay-results}

Table~\ref{tab:pc-decay-widths} gives the calculated $S$-wave partial
widths at the bound-state masses of models I--III. The errors propagate
the statistical interval of the $P_c(4312)$ calibration through both
phase space and the molecular wave function. The largest central
width within each sector is highlighted for each parent and model.
The proton projections of $\Sigma_c^{(*)}$ parents use the
$\Sigma_c^{(*)++}D^{(*)-}$ charge component. The charmonium--$\Delta^+$
and open-charm channels use normalized isospin states. We use these
widths to rank channels within each sector.

\begin{figure*}
    \centering
    \includegraphics[
        width=\textwidth,
        height=0.875\textheight,
        keepaspectratio
    ]{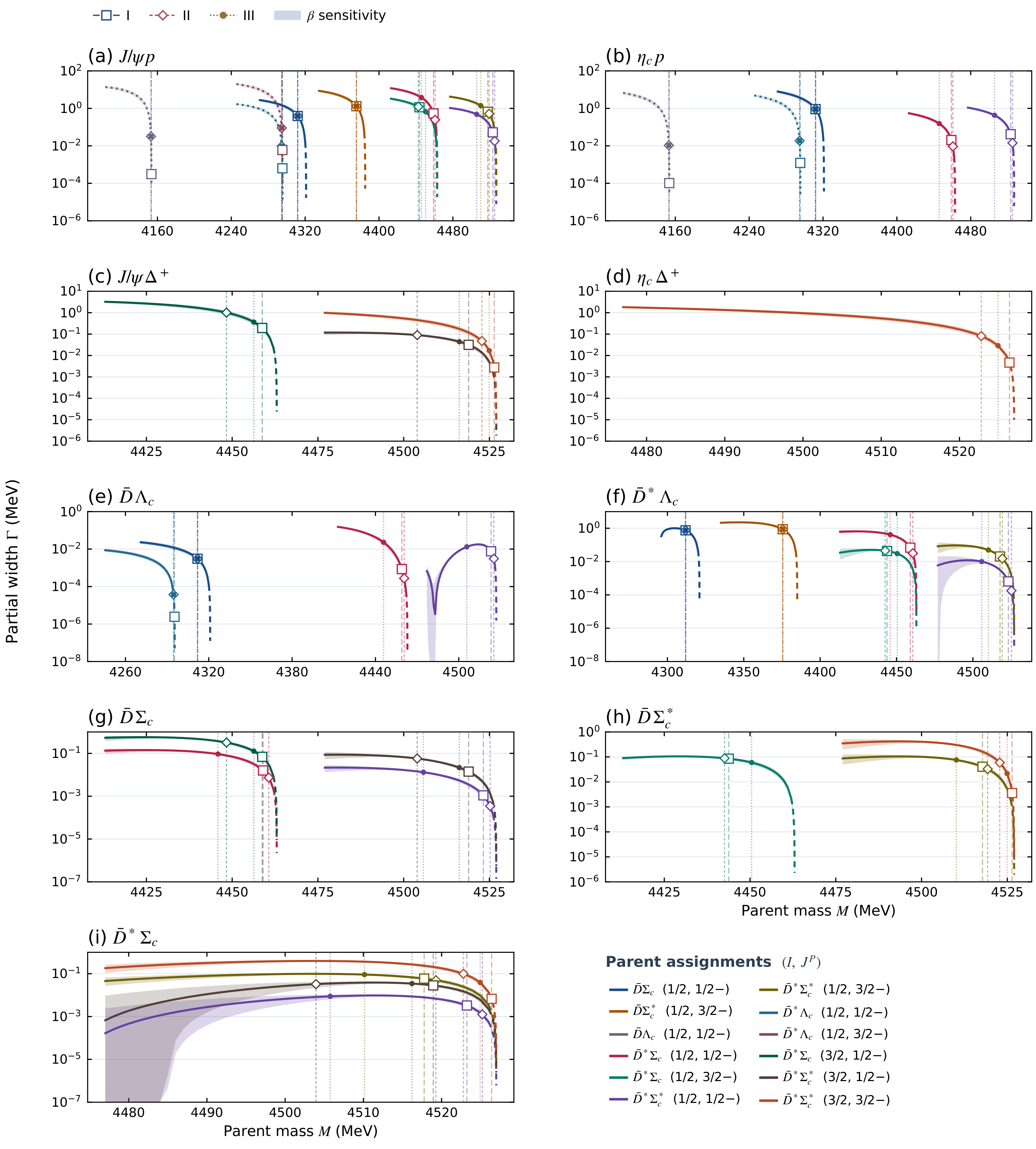}
    \caption{%
        \label{fig:pc-decay-widths}%
        Selected two-body $S$-wave partial widths versus parent mass.
        Panels (a)--(d) show hidden charm and (e)--(i) show open charm.
        Color identifies the parent. Vertical guides mark its theoretical
        masses, with squares, diamonds, and circles giving the widths in
        models I, II, and III. Pale bands span the widths for five Gaussian
        scales between $0.9\beta_0$ and $1.1\beta_0$ at fixed mass.
        The lower edge reaches zero where the amplitude changes sign
        between samples. Dashed tails extend the scan to $B=0.01$~MeV.
        Dotted curves in (a) and (b) give estimates for $\Lambda_c$ parents.%
    }
\end{figure*}

The curves in Fig.~\ref{fig:pc-decay-widths} are common to the three
fits. Each model samples them at its own parent mass. As the binding
energy $B$ decreases, the momentum scale $\beta_0=\sqrt{3\mu B}$
decreases and the molecule extends spatially. The resulting loss of
short-distance overlap can reduce a width even as the daughter
momentum grows. The bands show sensitivity to the assumed Gaussian
at fixed mass and are distinct from the refit errors in the table.

\begin{table*}[p]
\caption{$S$-wave partial decay widths in MeV at the parent masses of
models I--III. Errors are envelopes from statistical calibration
refits. Bold central values mark the largest width in each of the
hidden- and open-charm sectors for a given parent and model.
An asterisk on a final channel marks a charmonium--proton estimate
for a $\Lambda_c$ parent. A dagger marks a parent that becomes
unbound in part of the calibration interval. A dash indicates
that the parent has no open $S$-wave mode among the channels considered.}
\label{tab:pc-decay-widths}
\small
\setlength{\tabcolsep}{6pt}
\renewcommand{\arraystretch}{1.02}
\begin{ruledtabular}
\begin{tabular}{ll l r r r}
Parent & $J^P$ & Final channel & Model I & Model II & Model III \\
\hline
\multicolumn{6}{l}{$I=1/2$} \\
$\bar D\Sigma_c$ (fit) & $1/2^-$ & $J/\psi\,p$ & $0.393^{+0.041}_{-0.040}$ & $0.393^{+0.041}_{-0.040}$ & $0.393^{+0.041}_{-0.040}$ \\
 &  & $\eta_c p$ & $\mathbf{0.912}^{+0.100}_{-0.097}$ & $\mathbf{0.912}^{+0.100}_{-0.097}$ & $\mathbf{0.912}^{+0.100}_{-0.097}$ \\
 &  & $\bar D\Lambda_c$ & $(3.05^{+0.33}_{-0.32})\times10^{-3}$ & $(3.05^{+0.33}_{-0.32})\times10^{-3}$ & $(3.05^{+0.33}_{-0.32})\times10^{-3}$ \\
 &  & $\bar D^*\Lambda_c$ & $\mathbf{0.753}^{+0.047}_{-0.051}$ & $\mathbf{0.753}^{+0.047}_{-0.051}$ & $\mathbf{0.753}^{+0.047}_{-0.051}$ \\
$\bar D\Sigma_c^*$ & $3/2^-$ & $J/\psi\,p$ & $\mathbf{1.30}\pm 0.13$ & $\mathbf{1.30}\pm 0.13$ & $\mathbf{1.30}\pm 0.13$ \\
 &  & $\bar D^*\Lambda_c$ & $\mathbf{0.872}^{+0.073}_{-0.074}$ & $\mathbf{0.871}^{+0.073}_{-0.074}$ & $\mathbf{0.871}^{+0.073}_{-0.074}$ \\
$\bar D^*\Sigma_c$ & $1/2^-$ & $J/\psi\,p$ & $\mathbf{0.537}^{+0.056}_{-0.057}$ & $\mathbf{0.245}^{+0.025}_{-0.027}$ & $\mathbf{3.82}^{+1.06}_{-0.88}$ \\
 &  & $\eta_c p$ & $0.0205\pm 0.0022$ & $(9.33^{+0.97}_{-1.03})\times10^{-3}$ & $0.155^{+0.046}_{-0.037}$ \\
 &  & $\bar D\Lambda_c$ & $(8.6^{+1.4}_{-1.3})\times10^{-4}$ & $(2.78\pm 0.40)\times10^{-4}$ & $0.0229^{+0.0126}_{-0.0086}$ \\
 &  & $\bar D^*\Lambda_c$ & $\mathbf{0.0687}^{+0.0070}_{-0.0072}$ & $\mathbf{0.0318}^{+0.0033}_{-0.0035}$ & $\mathbf{0.414}^{+0.080}_{-0.079}$ \\
 &  & $\bar D\Sigma_c$ & $0.0159^{+0.0016}_{-0.0017}$ & $(7.41^{+0.75}_{-0.80})\times10^{-3}$ & $0.093\pm 0.017$ \\
$\bar D^*\Sigma_c$ & $3/2^-$ & $J/\psi\,p$ & $\mathbf{1.149}^{+0.095}_{-0.094}$ & $\mathbf{1.24}\pm 0.11$ & $\mathbf{0.666}^{+0.013}_{-0.019}$ \\
 &  & $\bar D^*\Lambda_c$ & $0.0433^{+0.0018}_{-0.0020}$ & $0.0450^{+0.0017}_{-0.0020}$ & $0.03015^{+0.00046}_{-0.00067}$ \\
 &  & $\bar D\Sigma_c^*$ & $\mathbf{0.0853}^{+0.0037}_{-0.0040}$ & $\mathbf{0.0888}^{+0.0038}_{-0.0042}$ & $\mathbf{0.05988}^{+0.00086}_{-0.00126}$ \\
$\bar D^*\Sigma_c^*$ & $1/2^-$ & $J/\psi\,p$ & $\mathbf{0.0525}^{+0.0050}_{-0.0052}$ & $\mathbf{0.0180}^{+0.0018}_{-0.0019}$ & $\mathbf{0.48}^{+0.12}_{-0.11}$ \\
 &  & $\eta_c p$ & $0.0419^{+0.0041}_{-0.0042}$ & $0.0142^{+0.0014}_{-0.0015}$ & $0.43^{+0.13}_{-0.10}$ \\
 &  & $\bar D\Lambda_c$ & $(\mathbf{7.63}^{+0.56}_{-0.60})\times10^{-3}$ & $(\mathbf{3.06}^{+0.27}_{-0.30})\times10^{-3}$ & $\mathbf{0.0132}^{+0.0033}_{-0.0048}$ \\
 &  & $\bar D^*\Lambda_c$ & $(6.40^{+0.77}_{-0.78})\times10^{-4}$ & $(1.78^{+0.21}_{-0.22})\times10^{-4}$ & $(10.0^{+1.6}_{-2.2})\times10^{-3}$ \\
 &  & $\bar D\Sigma_c$ & $(1.09^{+0.11}_{-0.12})\times10^{-3}$ & $(3.48^{+0.37}_{-0.39})\times10^{-4}$ & $0.0132^{+0.0033}_{-0.0031}$ \\
 &  & $\bar D^*\Sigma_c$ & $(3.28^{+0.26}_{-0.28})\times10^{-3}$ & $(1.27^{+0.12}_{-0.13})\times10^{-3}$ & $(8.80^{+0.85}_{-1.89})\times10^{-3}$ \\
$\bar D^*\Sigma_c^*$ & $3/2^-$ & $J/\psi\,p$ & $\mathbf{0.661}\pm 0.058$ & $\mathbf{0.522}\pm 0.049$ & $\mathbf{1.41}^{+0.25}_{-0.22}$ \\
 &  & $\bar D^*\Lambda_c$ & $0.0202^{+0.0022}_{-0.0021}$ & $0.0152\pm 0.0017$ & $0.0493^{+0.0095}_{-0.0087}$ \\
 &  & $\bar D\Sigma_c^*$ & $0.0406^{+0.0031}_{-0.0032}$ & $0.0328\pm 0.0028$ & $0.0756^{+0.0089}_{-0.0091}$ \\
 &  & $\bar D^*\Sigma_c$ & $\mathbf{0.0593}^{+0.0036}_{-0.0038}$ & $\mathbf{0.0498}^{+0.0035}_{-0.0036}$ & $\mathbf{0.0913}^{+0.0049}_{-0.0066}$ \\
$\bar D^*\Sigma_c^*$ & $5/2^-$ & No open $S$ wave & --- & --- & --- \\
$\bar D\Lambda_c$ & $1/2^-$ & $J/\psi\,p$${}^{\ast}$ & $\mathbf{3.11}\times10^{-4}{}^{\dagger}$ & $\mathbf{0.032}^{+0.021}_{-0.014}$ & $\mathbf{0.032}^{+0.021}_{-0.014}$ \\
 &  & $\eta_c p$${}^{\ast}$ & $1.03\times10^{-4}{}^{\dagger}$ & $0.0107^{+0.0069}_{-0.0048}$ & $0.0107^{+0.0069}_{-0.0048}$ \\
$\bar D^*\Lambda_c$ & $1/2^-$ & $J/\psi\,p$${}^{\ast}$ & $(6.3^{+6.2}_{-3.7})\times10^{-4}$ & $(9.6^{+4.5}_{-3.4})\times10^{-3}$ & $(9.6^{+4.5}_{-3.4})\times10^{-3}$ \\
 &  & $\eta_c p$${}^{\ast}$ & $(\mathbf{1.22}^{+1.20}_{-0.72})\times10^{-3}$ & $\mathbf{0.0186}^{+0.0088}_{-0.0066}$ & $\mathbf{0.0186}^{+0.0088}_{-0.0066}$ \\
 &  & $\bar D\Lambda_c$ & $(\mathbf{2.4}^{+2.4}_{-1.4})\times10^{-6}$ & $(\mathbf{3.7}^{+1.8}_{-1.3})\times10^{-5}$ & $(\mathbf{3.7}^{+1.8}_{-1.3})\times10^{-5}$ \\
$\bar D^*\Lambda_c$ & $3/2^-$ & $J/\psi\,p$${}^{\ast}$ & $(\mathbf{6.0}^{+5.9}_{-3.5})\times10^{-3}$ & $\mathbf{0.091}^{+0.043}_{-0.032}$ & $\mathbf{0.091}^{+0.043}_{-0.032}$ \\
\hline
\multicolumn{6}{l}{$I=3/2$} \\
$\bar D^*\Sigma_c$ & $1/2^-$ & $J/\psi\,\Delta^+$ & $\mathbf{0.193}^{+0.056}_{-0.046}$ & $\mathbf{1.00}^{+0.20}_{-0.18}$ & $\mathbf{0.364}\pm 0.044$ \\
 &  & $\bar D\Sigma_c$ & $\mathbf{0.069}^{+0.020}_{-0.016}$ & $\mathbf{0.320}^{+0.050}_{-0.049}$ & $\mathbf{0.127}\pm 0.015$ \\
$\bar D^*\Sigma_c^*$ & $1/2^-$ & $J/\psi\,\Delta^+$ & $\mathbf{0.0315}^{+0.0062}_{-0.0056}$ & $\mathbf{0.0899}^{+0.0084}_{-0.0091}$ & $\mathbf{0.0442}^{+0.0032}_{-0.0035}$ \\
 &  & $\bar D\Sigma_c$ & $0.0141^{+0.0036}_{-0.0030}$ & $\mathbf{0.0575}^{+0.0082}_{-0.0083}$ & $0.0216^{+0.0021}_{-0.0022}$ \\
 &  & $\bar D^*\Sigma_c$ & $\mathbf{0.0286}^{+0.0034}_{-0.0036}$ & $0.0328^{+0.0037}_{-0.0052}$ & $\mathbf{0.0348}^{+0.0011}_{-0.0014}$ \\
$\bar D^*\Sigma_c^*$ & $3/2^-$ & $J/\psi\,\Delta^+$ & $(2.7^{+1.7}_{-1.2})\times10^{-3}$ & $0.047^{+0.016}_{-0.013}$ & $0.0170^{+0.0046}_{-0.0040}$ \\
 &  & $\eta_c\Delta^+$ & $(\mathbf{4.7}^{+2.9}_{-2.0})\times10^{-3}$ & $\mathbf{0.081}^{+0.027}_{-0.022}$ & $\mathbf{0.0289}^{+0.0079}_{-0.0068}$ \\
 &  & $\bar D\Sigma_c^*$ & $(3.6^{+2.2}_{-1.5})\times10^{-3}$ & $0.059^{+0.019}_{-0.015}$ & $0.0218^{+0.0058}_{-0.0050}$ \\
 &  & $\bar D^*\Sigma_c$ & $(\mathbf{6.7}^{+4.1}_{-2.8})\times10^{-3}$ & $\mathbf{0.099}^{+0.028}_{-0.024}$ & $\mathbf{0.0389}^{+0.0098}_{-0.0087}$ \\
\end{tabular}
\end{ruledtabular}
\end{table*}

\subsection{The established peak region and the nearby partner}

For the calibrated $I=1/2$, $J^P=1/2^-$ $\bar D\Sigma_c$ level,
$\eta_c p$ is the stronger of the two proton modes. The ratio
$\Gamma(\eta_c p)/\Gamma(J/\psi\,p)=2.32$ is common to the three
fits. Heavy-quark spin symmetry gives $3$ in the pure-molecule limit
with equal phase space~\cite{Voloshin2019Pc}. The LHCb search in
$\Lambda_b^0\to\eta_c p K^-$ constrained the contribution through
$P_c(4312)^+$ to that sample~\cite{LHCb2020EtaCP}. In open charm,
$\bar D^*\Lambda_c$ stands out at $0.753$~MeV even though it opens
only $16.44$~MeV below the parent. In panel~(f) this width peaks
near $4305$~MeV as rising daughter phase space competes with the
declining molecular overlap. The $\bar D\Lambda_c$ width
is smaller by a factor of about $247$ because its spin-independent
rearrangement matrix element vanishes, leaving the hyperfine term.
The Bethe--Salpeter calculation of Li \textit{et al.} also
finds a wider $\bar D^{*0}\Lambda_c^+$ channel than
$\bar D^0\Lambda_c^+$~\cite{Li2023Pc4312}.

The $I=1/2$, $J^P=3/2^-$ $\bar D\Sigma_c^*$ partner near
$4375.5$~MeV gives nearly the same widths in all fits, about
$1.30$~MeV in $J/\psi\,p$ and $0.87$~MeV in
$\bar D^*\Lambda_c$. Both are search channels for this level.
The $\eta_c p$ and $\bar D\Lambda_c$ modes require at least
a $D$ wave, and the $\bar D\Sigma_c^*$ threshold is above the parent.

For the $I=1/2$, $J^P=1/2^-$ $\bar D^*\Sigma_c$ level,
$J/\psi\,p$ is $24.6$--$26.3$ times stronger than $\eta_c p$.
Its leading open-charm mode is $\bar D^*\Lambda_c$, followed
by $\bar D\Sigma_c$. The $\bar D\Lambda_c$ amplitude gives
the smallest width of the three. The $J/\psi\,p$ width ranges
from $0.245$~MeV in II to $3.82$~MeV in III as the binding
increases from $2.33$ to $17.15$~MeV.

For the $I=1/2$, $J^P=3/2^-$ $\bar D^*\Sigma_c$ level,
$J/\psi\,p$ remains accessible in an $S$ wave and $\eta_c p$
requires at least a $D$ wave. The $S$-wave $\bar D\Sigma_c^*$
width is about twice that of $\bar D^*\Lambda_c$ in each model.
The hadronic-loop calculation of Lin and Zou gives comparable
widths in these two modes for this spin at the observed peak
masses~\cite{LinZou2019Pc}. The preference for $\bar D\Sigma_c^*$
here and for $\bar D^*\Lambda_c$ in the $1/2^-$ member, together
with the different partial waves in $\eta_c p$, provide spin tests
for the $P_c(4440)$ and $P_c(4457)$ candidates.
The lower member has the larger $J/\psi\,p$ width in every fit.
It has $J^P=3/2^-$ in I and II and $1/2^-$ in III.

\subsection{Heavier isospin-$1/2$ partners and shallow levels}

For the $J^P=1/2^-$ $\bar D^*\Sigma_c^*$ partner, $J/\psi\,p$
and $\eta_c p$ both merit attention. The $\eta_c p$ width is
$0.79$--$0.89$ times the $J/\psi\,p$ width. Among the open-charm
modes, $\bar D\Lambda_c$ has the largest central width in each fit.
The $\bar D^*\Lambda_c$ mode is the weakest in I and II.
In III the $\bar D\Lambda_c$ and $\bar D\Sigma_c$ central widths
are nearly equal, and their
calibration intervals overlap. The dip in the $\bar D\Lambda_c$
curve in panel (e) comes from a sign change in the rearrangement
amplitude near $4483$~MeV, below the three predicted masses.

For the $J^P=3/2^-$ $\bar D^*\Sigma_c^*$ partner, $J/\psi\,p$
gives $0.522$--$1.41$~MeV and is the leading proton mode.
$\bar D^*\Sigma_c$ is the largest open-charm channel at the central
masses, followed by $\bar D\Sigma_c^*$ and $\bar D^*\Lambda_c$.
The $\eta_c p$ mode requires at least a $D$ wave.

For the $J^P=5/2^-$ $\bar D^*\Sigma_c^*$ partner, the only
$S$-wave pair among the isospin-allowed channels considered is
$\bar D^*\Sigma_c^*$ itself, whose threshold lies above the bound
state. Both $J/\psi\,p$ and $\bar D^*\Lambda_c$ can be reached in
a $D$ wave. Constituent decay through $\Sigma_c^*\to\Lambda_c\pi$
also permits $\bar D^{(*)}\Lambda_c\pi$ for the appropriate
$\Sigma_c^*$ parents~\cite{LinZou2019Pc}.

For the shallow $J^P=1/2^-$ $\bar D\Lambda_c$ level, both
charmonium--proton widths are estimates, with $J/\psi\,p$ about
three times larger than $\eta_c p$. Its open-charm channels are
closed at the bound-state mass. The model-I solution disappears for
part of the calibration interval.

The $J^P=1/2^-$ $\bar D^*\Lambda_c$ level favors $\eta_c p$
over $J/\psi\,p$ by about a factor of two. Although
$\bar D\Lambda_c$ is an allowed $S$-wave outlet, its central width stays
below $4\times10^{-5}$~MeV. For the $J^P=3/2^-$
$\bar D^*\Lambda_c$ level, $J/\psi\,p$ is the sole calculated
$S$-wave mode, and $\eta_c p$ and $\bar D\Lambda_c$ require at
least a $D$ wave. The $J/\psi\,p$ estimates for this level range
from $0.0060$~MeV in I to $0.091$~MeV in II and III, reflecting
the sensitivity of these shallow states to binding.

\subsection{Isospin-$3/2$ partners}

The $J^P=1/2^-$ $\bar D^*\Sigma_c$ level gives the largest
$J/\psi\,\Delta^+$ width among the isospin-$3/2$ states in each
fit, reaching $1.00$~MeV in II. Its open-charm signal is
$\bar D\Sigma_c$, with $0.069$--$0.320$~MeV. The
$\eta_c\Delta^+$ mode requires a $D$ wave.

For the $J^P=1/2^-$ $\bar D^*\Sigma_c^*$ level,
$J/\psi\,\Delta^+$ gives $0.031$--$0.090$~MeV. Both open-charm
channels merit attention. The larger central width is
$\bar D^*\Sigma_c$ in I and III and $\bar D\Sigma_c$ in II.
The $\eta_c\Delta^+$ channel again requires a $D$ wave.

For the $J^P=3/2^-$ $\bar D^*\Sigma_c^*$ level,
$\eta_c\Delta^+$ exceeds $J/\psi\,\Delta^+$ by a factor of
about $1.70$ in every fit. Its larger open-charm width is
$\bar D^*\Sigma_c$, followed by $\bar D\Sigma_c^*$. In I the
central widths are all below $0.007$~MeV because of the shallow
binding.

Exact isospin excludes charmonium--proton and
$\bar D^{(*)}\Lambda_c$ modes for these three partners.
The $\Delta^+$ is treated as stable at $1.232$~GeV and its
spatial widths are taken from the nucleon. The $p\pi^0$ and
$n\pi^+$ channels provide the corresponding experimental
reconstruction modes. Predicting the charmonium--$N\pi$ line
shape would require the $\Delta$ spectral distribution. Isospin
breaking in a predominantly $I=1/2$ state can also produce
$J/\psi\,\Delta^+$~\cite{Guo2019PcIsospin}. Comparing to total
widths would require the additional partial waves and multibody
channels along with a common char ge normalization.

\section{Conclusion}
\label{sec:conclusion}

We studied the binding and strong decays of hidden-charm pentaquarks in the hadronic molecular picture. We used the one-boson-exchange interaction to obtain the spectrum and the quark-interchange model to calculate two-body $S$-wave partial widths. We fixed the cutoff in each interaction using the mass of $P_c(4312)$ in the $I=1/2$, $J^P=1/2^-$ $\bar{D}\Sigma_c$ channel and examined how the predicted artners respond to the choice of form factor and to axial-vector
exchange.

The most consistent prediction of our one-boson-exchange calculation
is an $I=1/2$, $J^P=3/2^-$ $\bar D\Sigma_c^{*}$ state near
$4376$~MeV. Its mass changes little across the three interactions, and
the quark-interchange calculation identifies $J/\psi\,p$ and
$\bar D^{*}\Lambda_c$ as promising search channels. All three
interactions also yield an $I=1/2$ $\bar D^{*}\Sigma_c^{*}$ triplet
with $J^P=1/2^-,\,3/2^-,\,5/2^-$. The $5/2^-$ member requires at
least a $D$ wave to decay into $J/\psi\,p$.

The $a_0(980)$ exchange contributes an isospin-dependent central
force, while $a_1(1260)$ exchange alters the relative binding of
the spin partners. In the dipole calculation, adding $a_1(1260)$
increases the binding of the $I=1/2$, $J^P=1/2^-$
$\bar D^{*}\Sigma_c$ state and reduces that of its $3/2^-$ partner,
reversing their mass ordering. The two states favor different
open-charm $S$-wave modes, with $\bar D^{*}\Lambda_c$ leading for
$J^P=1/2^-$ and $\bar D\Sigma_c^{*}$ leading for $J^P=3/2^-$.
These decay patterns provide a way to distinguish the two spin
assignments experimentally.

In the $I=3/2$ sector, we predict a $\bar D^{*}\Sigma_c$ state with
$J^P=1/2^-$ and two $\bar D^{*}\Sigma_c^{*}$ states with
$J^P=1/2^-$ and $3/2^-$. Searches in $J/\psi\,\Delta$ and the
allowed open-charm channels, together with searches for other
members of the charge multiplets, can test these predictions.
The very shallow $\bar D^{(*)}\Lambda_c$ solutions warrant a
coupled-channel analysis with physical charge thresholds to
determine whether they persist as poles.

\begin{acknowledgments}
Hardikkumar Rathod gratefully acknowledges the financial support 
received from the University Grants Commission (UGC), Government 
of India, through the Junior Research Fellowship (JRF) scheme 
(NTA Reference No. 241610007146).
\end{acknowledgments}

\appendix

\section{Partial-wave basis and angular matrix elements}
\label{app:partial-waves}

At this order, the interaction acts on the light degrees of
freedom, and $j_1$ and $j_2$ denote the constituent hadron spins.
For a fixed meson--baryon pair, we use
\begin{equation}
\begin{aligned}
\mathcal{Y}_{LS}^{JM}(\hat{\mathbf r})
&=\sum_{m_S,m_L}
 C^{JM}_{S m_S,L m_L}\,Y_{Lm_L}(\hat{\mathbf r})
 |(j_1j_2)S m_S\rangle,\\
|(j_1j_2)S m_S\rangle
&=\sum_{m_1,m_2}C^{S m_S}_{j_1m_1,j_2m_2}
 |j_1m_1\rangle |j_2m_2\rangle .
\end{aligned}
\label{eq:app-angular-basis}
\end{equation}
Here $C$ denotes a Clebsch--Gordan coefficient in the
Condon--Shortley convention. Coupling $S$ and $L$ in the
displayed order fixes the relative phases of the
partial-wave states. Table~\ref{tab:app-basis} gives the allowed components and
their ordering for the seven configurations containing
an $S$ wave. Each basis refers to an isolated hadron pair.

\begin{table*}[t]
\centering
\caption{Ordered partial-wave bases for the negative-parity
antimeson--sextet-baryon channels. The notation is
${}^{2S+1}L_J$. The ordering is used in all angular matrices.}
\label{tab:app-basis}
\begin{ruledtabular}
\begin{tabular}{lll}
Hadron pair & $J^P$ & Ordered basis \\
\hline
$\bar D\Sigma_c$ & $1/2^-$ &
$({}^{2}S_{1/2})$ \\
$\bar D\Sigma_c^*$ & $3/2^-$ &
$({}^{4}S_{3/2},{}^{4}D_{3/2})$ \\
$\bar D^*\Sigma_c$ & $1/2^-$ &
$({}^{2}S_{1/2},{}^{4}D_{1/2})$ \\
$\bar D^*\Sigma_c$ & $3/2^-$ &
$({}^{4}S_{3/2},{}^{2}D_{3/2},{}^{4}D_{3/2})$ \\
$\bar D^*\Sigma_c^*$ & $1/2^-$ &
$({}^{2}S_{1/2},{}^{4}D_{1/2},{}^{6}D_{1/2})$ \\
$\bar D^*\Sigma_c^*$ & $3/2^-$ &
$({}^{4}S_{3/2},{}^{2}D_{3/2},{}^{4}D_{3/2},
{}^{6}D_{3/2},{}^{6}G_{3/2})$ \\
$\bar D^*\Sigma_c^*$ & $5/2^-$ &
$({}^{6}S_{5/2},{}^{2}D_{5/2},{}^{4}D_{5/2},
{}^{6}D_{5/2},{}^{4}G_{5/2},{}^{6}G_{5/2})$ \\
\end{tabular}
\end{ruledtabular}
\end{table*}

\subsection{Spin and isospin projections}

Projecting the light-spin operators onto the physical
hadron states gives
\begin{equation}
\begin{aligned}
P_{\bar D}\boldsymbol{\sigma}_{L1}P_{\bar D}&=0,\\
P_{\bar D^*}\boldsymbol{\sigma}_{L1}P_{\bar D^*}
 &=\mathbf s_1,\\
P_{\Sigma_c}\mathbf S_{L2}P_{\Sigma_c}
 &=\frac{2}{3}\boldsymbol{\sigma}_2,\\
P_{\Sigma_c^*}\mathbf S_{L2}P_{\Sigma_c^*}
 &=\frac{2}{3}\mathbf s_2.
\end{aligned}
\label{eq:app-light-projection}
\end{equation}
Here $P_H$ projects onto hadron $H$, and $\mathbf s_i$
denotes its physical angular-momentum operator.
The Pauli matrices $\boldsymbol{\sigma}_2=2\mathbf s_2$
apply to the spin-$1/2$ $\Sigma_c$ subspace.
The operators $\mathbf s_1$ in $\bar D^*$ and
$\mathbf s_2$ in $\Sigma_c^*$ act in the spin-one and
spin-$3/2$ representations, respectively.

For expressions written with angular-momentum generators,
we use $P_B\mathbf S_{L2}P_B=c_B\mathbf s_2$, where
$c_B=4/3$ for $\Sigma_c$ and $c_B=2/3$ for $\Sigma_c^*$.

For a $\bar D^*B$ pair, the spin--spin operator defined above
has the partial-wave matrix elements
\begin{equation}
\begin{aligned}
&\bigl\langle LS\big|
\boldsymbol{\sigma}_{L1}\cdot\mathbf S_{L2}
\big|L'S'\bigr\rangle_J \\
&\quad=\delta_{LL'}\delta_{SS'}\frac{c_B}{2}
\bigl[S(S+1)-j_1(j_1+1)-j_2(j_2+1)\bigr].
\end{aligned}
\label{eq:app-spin-matrix}
\end{equation}
Here $S$ is the total constituent spin, and $c_B$ is the
baryon light-spin projection factor. The Kronecker deltas
show that the spin--spin interaction preserves both $L$ and $S$.

\subsection{Tensor matrix elements}

The tensor interaction couples the spin and orbital
degrees of freedom. Its partial-wave matrix elements
are obtained by projecting $\mathcal T(\hat{\mathbf r})$
onto Eq.~\eqref{eq:app-angular-basis}.
For a fixed $\bar D^*B$ pair, the general result is
\begin{equation}
\begin{aligned}
\mathsf T_{LS,L'S'}^{J}
&=N_k\sqrt{2k+1}\,
 (-1)^{S'+L+J}\\
&\quad\times
 \widehat L\,\widehat{L'}\,
 \widehat S\,\widehat{S'}\\
&\quad\times
\begin{pmatrix}
L&k&L'\\
0&0&0
\end{pmatrix}
\begin{Bmatrix}
L&S&J\\
S'&L'&k
\end{Bmatrix}\\
&\quad\times
\begin{Bmatrix}
j_1&j_2&S\\
j_1&j_2&S'\\
1&1&k
\end{Bmatrix}R_1R_2.
\end{aligned}
\label{eq:app-tensor-recoupling}
\end{equation}
Here $\widehat x=\sqrt{2x+1}$, and $k$ denotes the
common rank of the spin and orbital tensors.
The coefficient $N_k$ specifies the normalization
of the tensor operator. For the interaction
considered here, $k=2$ and $N_2=\sqrt{6}$.

The reduced spin matrix elements are
$R_1=\sqrt{j_1(j_1+1)(2j_1+1)}$ and
$R_2=c_B\sqrt{j_2(j_2+1)(2j_2+1)}$, where $c_B$
accounts for the baryon light-spin projection.
The parentheses and the two sets of braces denote
Wigner $3j$, $6j$, and $9j$ symbols, respectively.  

Equation~\eqref{eq:app-tensor-recoupling} generates all
tensor entries in the ordering of
Table~\ref{tab:app-basis}. The angular-momentum selection
rules permit $L'=L,L\pm2$, subject to the triangle
conditions. Thus the tensor force induces $S$--$D$
and $D$--$G$ mixing, while its $S$-wave diagonal
matrix element and direct $S$--$G$ matrix elements
vanish. The resulting matrices are real and symmetric.

For the isolated $\bar D\Sigma_c$ and
$\bar D\Sigma_c^*$ pairs, both spin--spin and tensor
matrix elements vanish because the diagonal light-spin
operator of $\bar D$ is zero. In particular, the
allowed $D$ wave of $\bar D\Sigma_c^*$ does not mix
with its $S$ wave through these interactions.
This statement does not exclude
$\bar D\leftrightarrow\bar D^*$ transitions in a
calculation coupling different hadron pairs.

\section{Effective interaction vertices}
\label{app:lagrangians}

The exchange potentials are generated by coupling the
light degrees of freedom in the two hadrons to the
exchanged mesons. We use the effective fields
$\psi_1=q_L$ and $\psi_2=d_L$ for the antimeson light
quark and the sextet-baryon light diquark, respectively;
the heavy-spin indices are suppressed~\cite{Yan2021Axial}.
For a common notation at the two vertices, define
\begin{equation}
\begin{aligned}
\mathbf O_1&=\boldsymbol\sigma_{L1},&
\mathbf O_2&=\mathbf S_{L2},\\
X_1^a&=\tau_1^a,&X_2^a&=T_2^a.
\end{aligned}
\label{eq:app-vertex-operators}
\end{equation}
Here $i=1,2$ labels the hadron, while repeated isospin
indices $a$ and Cartesian indices $k,l$ are summed.

With nonrelativistic external-state normalization, we
define the momentum-space potential by
$\widetilde V_b=-\mathcal M_{b,\mathrm{NR}}$, where
$i\mathcal M_{b,\mathrm{NR}}$ is the connected tree-level
exchange amplitude.

The vertices are written in the static limit and at
leading order in the heavy-quark expansion. They
preserve spatial rotations, parity, and global
isospin symmetry, with real couplings ensuring
Hermiticity. Since the interaction operators act
only on the light degrees of freedom, the vertices
are independent of the heavy-quark spins. Physical
hadron mass splittings are retained in the kinetic
terms. The pseudoscalar vertices represent the
leading one-Goldstone derivative interactions.

\subsection{Pseudoscalar vertices}

The leading pion and eta interactions couple their
spatial gradients to the light-spin operators,
\begin{align}
\mathcal L_\pi
&=\sum_{i=1}^{2}\frac{g_i}{\sqrt{2}\,f_\pi}
\psi_i^\dagger X_i^a
\mathbf O_i\cdot\boldsymbol\nabla\pi^a\,\psi_i,
\label{eq:app-L-pi}\\
\mathcal L_\eta
&=\sum_{i=1}^{2}\frac{g_i}{\sqrt{6}\,f_\eta}
\psi_i^\dagger
\mathbf O_i\cdot\boldsymbol\nabla\eta\,\psi_i.
\label{eq:app-L-eta}
\end{align}
The eta coefficient includes the nonstrange octet
factor $1/\sqrt{3}$ at each vertex~\cite{Liu2021OBE}.
The two derivatives supply the momentum-dependent
spin product in Eqs.~\eqref{eq:piq} and~\eqref{eq:etaq}.

\subsection{Scalar vertices}

Scalar fields couple to the light-source densities,
\begin{align}
\mathcal L_\sigma
&=\sum_{i=1}^{2}g_{\sigma i}
\psi_i^\dagger\sigma\psi_i,
\label{eq:app-L-sigma}\\
\mathcal L_{a_0}
&=\sum_{i=1}^{2}g_{a_0,i}
\psi_i^\dagger X_i^a a_0^a\psi_i.
\label{eq:app-L-a0}
\end{align}
These vertices generate the spin-independent
interactions. Their couplings are
independent at the Lagrangian level; the benchmark
matching between the sigma and $a_0$ strengths is
specified in Sec.~\ref{sec:scalar}.

\subsection{Vector vertices}

The static vector interaction is organized into
electric, magnetic, and quadrupole terms. To write
rho and omega exchange together, introduce
\begin{equation}
\mathcal V_{\rho i}^{\mu}=X_i^a\rho^{a\mu},
\qquad
\mathcal V_{\omega i}^{\mu}=\omega^\mu\mathbf1.
\label{eq:app-vector-fields}
\end{equation}
For $V=\rho,\omega$, the interaction reads
\begin{equation}
\begin{aligned}
\mathcal L_V
&=\sum_{i=1}^{2}g_{Vi}
\psi_i^\dagger\mathcal V_{Vi}^{0}\psi_i\\
&\quad-\sum_{i=1}^{2}b_{Vi}\psi_i^\dagger
\mathbf O_i\cdot
(\boldsymbol\nabla\times\boldsymbol{\mathcal V}_{Vi})
\psi_i\\
&\quad+\frac{h_{V2}}{2M_2^2}
\psi_2^\dagger Q_{L2,kl}
(\partial_k\partial_l\mathcal V_{V2}^{0})\psi_2,
\end{aligned}
\label{eq:app-L-vector}
\end{equation}
where $b_{Vi}$ is defined in Eq.~\eqref{eq:magnetic}.
The quadrupole operator of the spin-one light diquark is
\begin{equation}
Q_{L2,kl}
=\frac12\{S_{L2,k},S_{L2,l}\}
-\frac{\delta_{kl}}3\mathbf S_{L2}^{\,2}.
\label{eq:app-quadrupole-cartesian}
\end{equation}
This operator gives $Q_{L2}(\hat{\mathbf r})$ upon
contraction with $\hat r_k\hat r_l$. 

\subsection{Axial-vector vertex}

The axial-current prescription of Sec.~\ref{sec:axial}
couples the $a_1$ field to the same light-spin source
as the pion~\cite{Yan2021Axial}. Its additional interaction is
\begin{equation}
\mathcal L_{a_1}
=\sum_{i=1}^{2}\frac{\lambda_i g_i m_{a_1}}
{\sqrt{2}\,f_\pi}
\psi_i^\dagger X_i^a
\mathbf O_i\cdot\mathbf a_1^{\,a}\psi_i.
\label{eq:app-L-a1}
\end{equation}

With metric signature $(+,-,-,-)$, the static spatial
propagator of the massive axial field is
\begin{equation}
D^{(a_1)}_{kl}(0,\mathbf q)
=\frac{-i}{\mathbf q^2+m_{a_1}^2}
\left(\delta_{kl}+\frac{q_kq_l}{m_{a_1}^2}\right).
\label{eq:app-axial-propagator}
\end{equation}
Contracting its numerator with the two spin sources gives
\begin{equation}
O_1^k\left(\delta_{kl}+\frac{q_kq_l}{m_{a_1}^2}\right)O_2^l
=\mathcal S+\frac{\mathcal Q(\mathbf q)}{m_{a_1}^2}.
\label{eq:app-axial-contraction}
\end{equation}
Together with the two factors of $m_{a_1}$ from the
vertices, this produces the numerator in
Eq.~\eqref{eq:a1q}. Both contributions are retained
before contact subtraction.

The vertex form factors and the contact subtraction
are applied to the resulting exchange amplitudes
using the regularization in Sec.~\ref{sec:regularization}
and the subtraction prescription stated after
Eq.~\eqref{eq:quadrupole}.

\section{Wavefunctions and momentum routing}
\label{dec:appspace}

\subsection{Internal hadron states}

Write $g_a(\mathbf x)=\pi^{-3/4}a^{-3/2}
\exp[-\mathbf x^2/(2a^2)]$. For meson $(xy)$ with total momentum
$\mathbf P$, masses $m_x,m_y$ and constituent momenta
$\mathbf p_x,\mathbf p_y$, the internal wavefunction is
\begin{equation}
 \phi_{xy}=g_{\beta_{xy}}(\boldsymbol\ell),\qquad
 \boldsymbol\ell=\mathbf p_y-\frac{m_y}{m_x+m_y}\mathbf P .
 \label{dec:meswf}
\end{equation}
It has unit norm in $d^3\ell$. The fixed internal widths
$\beta_{\bar D},\beta_{\bar D^*},\beta_{\eta_c},\beta_{J/\psi}$
are $0.60,0.52,0.83,0.73$ GeV, respectively~\cite{Wang2020Interchange}.
For baryon $(hrs)$ let $r,s$ be the equal-mass light pair and $h$
the remaining constituent. The Jacobi momenta and wavefunction are
\begin{align}
 \boldsymbol\rho&=(\mathbf p_r-\mathbf p_s)/\sqrt2,\nonumber\\
 \boldsymbol\lambda&=\sqrt{\frac32}\,
 \frac{m_h(\mathbf p_r+\mathbf p_s)-2m_q\mathbf p_h}{m_h+2m_q},
 \nonumber\\
 \phi_{hrs}&=3^{3/4}g_{\alpha_\rho}(\boldsymbol\rho)
                       g_{\alpha_\lambda}(\boldsymbol\lambda).
 \label{dec:barwf}
\end{align}
At fixed total momentum the measure for two independent quark momenta
is $3^{-3/2}d^3\rho\,d^3\lambda$. This gives the prefactor in
Eq.~\eqref{dec:barwf}. We use $(\alpha_\rho,\alpha_\lambda)=
(0.40,0.49)$ GeV for $\Sigma_c^{(*)}$ and $(0.40,0.40)$ GeV for
the proton~\cite{Wang2020Interchange}. We use the $\Sigma_c$ widths for
$\Lambda_c$ and adopt the proton widths for the
$\Delta^+$ as a spatial approximation.

\subsection{Spatial integral for a specified pair}

For each ordered pair $ij$, define $d_n=\delta_{ni}-\delta_{nj}$.
Write $\mathbf p_n$ and $\mathbf p_n'$ for momenta before and after
the interaction. In $F_{1t}$ the outgoing meson has
$\mathbf k=\mathbf p'_1+\mathbf p'_t$. Fixing
$\mathbf p_3,\mathbf p_4$ as the independent internal momenta gives
\begin{align}
 \mathbf p_5&=-\mathbf p-\mathbf p_3-\mathbf p_4,\nonumber\\
 \mathbf p_1&=\mathbf k-\mathbf p_t-(d_1+d_t)\mathbf q,\nonumber\\
 \mathbf p_2&=\mathbf p-\mathbf p_1,\qquad
 \mathbf p'_n=\mathbf p_n+d_n\mathbf q .
 \label{dec:routing}
\end{align}
Insert unprimed momenta in the two incident wavefunctions and primed
momenta in the two final ones. At fixed $\mathbf k,\mathbf p,\mathbf q$,
the internal overlap and the spatial matrix element of kernel $X$ are
\begin{align}
 W^{(t)}_{ij}&=\int d^3p_3\,d^3p_4\;\phi_C^*\phi_D^*\phi_A\phi_B,
 \nonumber\\
 \mathcal I^{(t)}_{ij,X}&=\int d^3q\,v_X^{ij}(q)\,W^{(t)}_{ij}.
 \label{dec:overlap}
\end{align}
For the spin-independent confinement term $v_{\rm L}^{ij}=v_{\rm L}$.

For the hidden-charm momentum routing, define the light-quark mass
fraction $x_q=m_q/(m_c+m_q)$. At zero momentum transfer, the five
arguments are
\begin{align}
 \boldsymbol\ell_A^0
  &=\mathbf p_3-\mathbf k+(1-x_q)\mathbf p,\nonumber\\
 \boldsymbol\ell_C^0
  &=\mathbf p_3-\mathbf k/2,\nonumber\\
 (\mathbf p'_2,\mathbf p'_4,\mathbf p'_5)^0
  &=(\mathbf p+\mathbf p_3-\mathbf k,\mathbf p_4,\mathbf p_5).
 \label{dec:routingzero}
\end{align}
For each interacting pair, add the corresponding coefficient from
Table~\ref{dec:routetab} times $\mathbf q$ to each argument.
The initial baryon is always $(345)$.

\begin{table}[tbp]
\caption{Transfer shifts of the five hidden-charm arguments in
Eq.~\eqref{dec:routingzero}. The sign convention is
$\mathbf p'_i-\mathbf p_i=+\mathbf q$ for ordered $ij$.
Exchanging $4$ and $5$ supplies the light-quark partners.}
\label{dec:routetab}
\begin{ruledtabular}
\begin{tabular}{c r r r r r}
$ij$ & $\ell_A$ & $\ell_C$ &
$\mathbf p'_2$ & $\mathbf p'_4$ & $\mathbf p'_5$\\\hline
23 & $-1$ & $-1$ & $0$ & $0$ & $0$\\
24 & $0$ & $0$ & $1$ & $-1$ & $0$\\
13 & $0$ & $-1$ & $0$ & $0$ & $0$\\
14 & $1$ & $0$ & $1$ & $-1$ & $0$\\
12 & $1$ & $0$ & $0$ & $0$ & $0$\\
34 & $1$ & $1$ & $1$ & $-1$ & $0$\\
\end{tabular}
\end{ruledtabular}
\end{table}

For open charm, use $t=4$ or $5$ in Eq.~\eqref{dec:routing}
with the corresponding final meson and baryon assignments of
Fig.~\ref{dec:figtop}.

\section{Color, spin and isospin recoupling}
\label{dec:appspin}

\subsection{Color phases and the elementary factors}

Let $a_n$ be the color index of constituent $n$, with $n=1$
labeling the antiquark. For a partition $(1t)(rsu)$, the normalized
color tensor is the product of a meson singlet and a baryon singlet,
\begin{equation}
 \mathcal C_{(1t)(rsu)}
 =\frac{\delta_{a_1a_t}}{\sqrt{3}}\,
  \frac{\epsilon_{a_ra_sa_u}}{\sqrt{6}} .
 \label{dec:colortensors}
\end{equation}
The squared components of $\delta$ and $\epsilon$ sum to $3$ and
$6$, respectively, giving the common normalization $1/\sqrt{18}$.
The initial state uses $(12)(345)$. The final states use $(13)(245)$
for hidden charm and $(14)(325)$ and $(15)(324)$ for open charm, in
the order shown in Fig.~\ref{dec:figtop}.

We evaluate the factors $c_{ij}^{(t)}$ in Table~\ref{dec:colorstab}
by contracting the initial and final tensors with
$\mathbf t_i\cdot\mathbf t_j$. For quarks the generators obey
\begin{equation}
 \sum_a(t^a)_{\alpha\beta}(t^a)_{\gamma\delta}
  =\tfrac12\delta_{\alpha\delta}\delta_{\beta\gamma}
   -\tfrac16\delta_{\alpha\beta}\delta_{\gamma\delta}.
 \label{dec:fierz}
\end{equation}
On the antiquark line we use $t^a_{\bar q}=-(t^a_q)^*$.
The order of the baryon labels fixes the sign of $\epsilon$ and
must be consistent with the external-state phases.

\subsection{Spin recoupling for a specified interaction}

Use Condon--Shortley Clebsch--Gordan coefficients for the five
spin-$1/2$ constituents. In the product basis
$|\sigma\rangle=|m_1m_2m_3m_4m_5\rangle$, let
$U_i(\sigma)=\langle\sigma|i;JM\rangle$ and
$U_t(\sigma)=\langle\sigma|F_{1t};JM\rangle$. The spin overlaps are
\begin{align}
 R_t&=\sum_\sigma U_t^*(\sigma)U_i(\sigma),\nonumber\\
 H_{ij}^{(t)}&=\tfrac12\sum_\sigma U_t^*(\sigma)U_i(P_{ij}\sigma)
              -\tfrac14 R_t .
 \label{dec:spinpair}
\end{align}
Here $P_{ij}$ exchanges $m_i$ and $m_j$, so
$\mathbf s_i\cdot\mathbf s_j=P_{ij}/2-1/4$. Both overlaps are
independent of $M$.

For hidden charm the light pair $45$ has spin $r=1$ in both
$[(12)_{s_A}(3r)_{s_B}]_J$ and $[(13)_{s_C}(2r)_{s_D}]_J$.
With $\widehat s=\sqrt{2s+1}$,
\begin{equation}
 R_3=\widehat s_A\widehat s_B\widehat s_C\widehat s_D
 \begin{Bmatrix}
  \tfrac12&\tfrac12&s_A\\
  \tfrac12&1&s_B\\
  s_C&s_D&J
 \end{Bmatrix}.
 \label{dec:9j}
\end{equation}
Let $[P_{ij}]=\sum_\sigma U_3^*(\sigma)U_i(P_{ij}\sigma)$ and
$e(s)=s(s+1)/2-3/4$. The four prior representatives give
\begin{align}
 H_{23}^{(3)}&=[P_{23}]/2-R_3/4,&
 H_{24}^{(3)}&=[P_{24}]/2-R_3/4,\nonumber\\
 H_{13}^{(3)}&=e(s_C)R_3,&
 H_{14}^{(3)}&=[P_{14}]/2-R_3/4 .
 \label{dec:four}
\end{align}
The additional post terms are $H_{12}^{(3)}=e(s_A)R_3$ and
$H_{34}^{(3)}=[P_{34}]/2-R_3/4$. The light baryon has $s_D=1/2$
for the proton component and $s_D=3/2$ for $\Delta^+$.

For open charm, the baryon light-pair spin is coupled to the charm
spin in the order shown below.
\begin{align}
 i&:\ [(12)_{s_A}((45)_1\,3)_{s_B}]_J,\nonumber\\
 F_{14}&:\ [(14)_{s_C}((25)_{r_f}\,3)_{s_D}]_J,\nonumber\\
 F_{15}&:\ [(15)_{s_C}((24)_{r_f}\,3)_{s_D}]_J .
 \label{dec:opentrees}
\end{align}
Here $r_f=0$ for $\Lambda_c$ and $r_f=1$ for $\Sigma_c^{(*)}$.
For a tree $[(1y)_{s_m}((uv)_r\,3)_{s_b}]_J$, its product-basis
coefficient is
\begin{align}
 U(\sigma)
 &=C^{s_m\mu}_{\frac12 m_1,\frac12 m_y}
   C^{r\lambda}_{\frac12 m_u,\frac12 m_v}
   C^{s_b\eta}_{r\lambda,\frac12 m_3}
   C^{JM}_{s_m\mu,s_b\eta},
 \label{dec:spinbasis}
\end{align}
where $\mu=m_1+m_y$, $\lambda=m_u+m_v$, and $\eta=\lambda+m_3$.
Substituting these coefficients in Eq.~\eqref{dec:spinpair} gives
the overlaps for both open-charm clusterings.

For the $F_{14}$ identity overlap, couple the charm spin last and let
$K$ denote the total spin of lines $1,2,4,5$. The recoupling
coefficient is
\begin{equation}
 A_K(s_m,r,s_b)=(-1)^{s_m+r+\frac12+J}\widehat s_b\widehat K
 \begin{Bmatrix}s_m&r&K\\ \tfrac12&J&s_b\end{Bmatrix}.
 \label{dec:open6j}
\end{equation}
The resulting overlap is
\begin{align}
 R_4={}&\sum_K A_K(s_A,1,s_B)A_K(s_C,r_f,s_D)
 \widehat s_A\widehat{1}\,\widehat s_C\widehat r_f
 \nonumber\\[-1pt]
 &\hspace{19mm}\times
 \begin{Bmatrix}\tfrac12&\tfrac12&s_A\\
                \tfrac12&\tfrac12&1\\ s_C&r_f&K\end{Bmatrix}.
 \label{dec:open9j}
\end{align}

\subsection{Flavor projections and normalization of the channels}

For open charm, the flavor factor is
$f_t=\langle\varphi_{F_{1t}}|\varphi_i\rangle$ for normalized
light-quark states in slots $(2,4,5)$. We use $I_3=+1/2$, couple
baryon isospin first, and choose $(du-ud)/\sqrt2$ for the ordered
$\Lambda_c$ light pair. Table~\ref{dec:flavortab} gives the overlaps.

\begin{table}[tbp]
\caption{Open-charm flavor overlaps for complete meson--baryon
states in the baryon-first isospin convention. The charmed baryons
identify the light-pair isospins.}
\label{dec:flavortab}
\begin{ruledtabular}
\begin{tabular}{l c c c}
Baryons in $AB\to CD$ & $I$ & $f_4$ & $f_5$\\\hline
$\Sigma_c^{(*)}\to\Lambda_c$       & $1/2$ & $\sqrt3/2$ & $\sqrt3/2$\\
$\Sigma_c^{(*)}\to\Sigma_c^{(*)}$ & $1/2$ & $-1/2$ & $-1/2$\\
$\Sigma_c^{(*)}\to\Sigma_c^{(*)}$ & $3/2$ & $1$ & $1$\\
\end{tabular}
\end{ruledtabular}
\end{table}

The charmonium--proton amplitudes use the
$\Sigma_c^{(*)++}D^{(*)-}$ charge component of Ref.~\cite{Wang2020Interchange}, with $f_3=1$. The charmonium--$\Delta^+$ amplitudes use the normalized $I=3/2$ state, which also gives $f_3=1$.

The combined color--flavor--spin coefficients are
\begin{equation}
 K_{ij,{\rm C}}^{(t)}=K_{ij,{\rm L}}^{(t)}=c_{ij}^{(t)} f_t R_t,
 \qquad K_{ij,{\rm H}}^{(t)}=c_{ij}^{(t)}f_t H_{ij}^{(t)} .
 \label{dec:factors}
\end{equation}

\makeatletter
\newenvironment{PcAppendixTable}[1][\columnwidth]{%
  \par\addvspace{\intextsep}%
  \noindent\begin{minipage}{#1}%
    \def\@captype{table}\centering
}{%
  \end{minipage}\par\addvspace{\intextsep}%
}
\makeatother

\section{Channel coefficients for the three mass models}
\label{dec:apptables}

Tables~\ref{dec:hiddentable} and \ref{dec:opentable} list the
combined color--flavor--spin products of Eq.~\eqref{dec:factors}.
The scalar $C_{\rm CL}$ sets the Coulomb and linear vector in each
caption. Table~\ref{dec:hiddentable} gives the six independent
hidden-charm hyperfine coefficients. Table~\ref{dec:opentable} gives the
prior and post hyperfine vectors for the open-charm clustering $F_{14}$.
All entries have $P=-$ and apply to the three mass models in
Table~\ref{tab:models}.

\subsection{Hidden charm}

Table~\ref{dec:hiddentable} lists six hyperfine coefficients for
$F_{13}$. For each pair group, the numbers below give its position
in the prior or post diagram order.
\begin{gather}
 \mathbf h=(h_{23},h_{24+25},h_{13},h_{14+15},h_{12},h_{34+35}).
 \label{dec:hvec}
\end{gather}

\begin{PcAppendixTable}
\caption{Hidden-charm color--flavor--spin coefficients for evaluated
channels. In the six-group order of Eq.~\eqref{dec:hvec}, the Coulomb
and linear coefficients are $C_{\rm CL}(1,-1,-1,1,-1,-1)$.}
\label{dec:hiddentable}
\small
\setlength{\tabcolsep}{2pt}
\begin{ruledtabular}
\begin{tabular}{l c c l r l}
$AB$ & $I$ & $J$ & $CD$ & $C_{\rm CL}$ & $\mathbf h$\\
\hline
$\bar D\,\Sigma_c$ & $\frac{1}{2}$ & $\frac{1}{2}$ & $\eta_c p$ & $\frac{2}{9}$ & $\frac{1}{18}\,(3,2,3,2,3,2)$\\
$\bar D\,\Sigma_c$ & $\frac{1}{2}$ & $\frac{1}{2}$ & $J/\psi\,p$ & $- \frac{2 \sqrt{3}}{27}$ & $\frac{\sqrt{3}}{54}\,(1,-2,1,-2,-3,-2)$\\
$\bar D\,\Sigma_c^*$ & $\frac{1}{2}$ & $\frac{3}{2}$ & $J/\psi\,p$ & $- \frac{4 \sqrt{3}}{27}$ & $\frac{\sqrt{3}}{27}\,(1,-2,1,-2,-3,1)$\\
$\bar D^*\,\Sigma_c$ & $\frac{1}{2}$ & $\frac{1}{2}$ & $\eta_c p$ & $- \frac{2 \sqrt{3}}{27}$ & $\frac{\sqrt{3}}{54}\,(1,-2,-3,-2,1,-2)$\\
$\bar D^*\,\Sigma_c$ & $\frac{1}{2}$ & $\frac{1}{2}$ & $J/\psi\,p$ & $\frac{10}{27}$ & $\frac{1}{54}\,(7,10,-5,-6,-5,10)$\\
$\bar D^*\,\Sigma_c$ & $\frac{1}{2}$ & $\frac{3}{2}$ & $J/\psi\,p$ & $\frac{4}{27}$ & $\frac{1}{27}\,(5,2,-1,0,-1,2)$\\
$\bar D^*\,\Sigma_c^*$ & $\frac{1}{2}$ & $\frac{1}{2}$ & $\eta_c p$ & $\frac{4 \sqrt{6}}{27}$ & $\frac{\sqrt{6}}{27}\,(-1,2,3,-1,-1,-1)$\\
$\bar D^*\,\Sigma_c^*$ & $\frac{1}{2}$ & $\frac{1}{2}$ & $J/\psi\,p$ & $\frac{4 \sqrt{2}}{27}$ & $\frac{\sqrt{2}}{27}\,(-1,2,-1,-3,-1,-1)$\\
$\bar D^*\,\Sigma_c^*$ & $\frac{1}{2}$ & $\frac{3}{2}$ & $J/\psi\,p$ & $\frac{4 \sqrt{5}}{27}$ & $\frac{\sqrt{5}}{27}\,(-1,2,-1,0,-1,-1)$\\
\hline
$\bar D^*\,\Sigma_c$ & $\frac{3}{2}$ & $\frac{1}{2}$ & $J/\psi\,\Delta^+$ & $\frac{4 \sqrt{2}}{27}$ & $\frac{\sqrt{2}}{27}\,(-1,-1,-1,-3,-1,2)$\\
$\bar D^*\,\Sigma_c^*$ & $\frac{3}{2}$ & $\frac{1}{2}$ & $J/\psi\,\Delta^+$ & $- \frac{4}{27}$ & $\frac{1}{27}\,(7,1,1,3,1,1)$\\
$\bar D^*\,\Sigma_c^*$ & $\frac{3}{2}$ & $\frac{3}{2}$ & $\eta_c\Delta^+$ & $\frac{2 \sqrt{15}}{27}$ & $\frac{\sqrt{15}}{54}\,(-1,-1,3,-1,-1,-1)$\\
$\bar D^*\,\Sigma_c^*$ & $\frac{3}{2}$ & $\frac{3}{2}$ & $J/\psi\,\Delta^+$ & $\frac{2}{27}$ & $\frac{1}{54}\,(11,-1,-1,-9,-1,-1)$\\
\end{tabular}
\end{ruledtabular}
\end{PcAppendixTable}

The groups $23$ ($32$ in the post order) and $14+15$ occur in both
amplitudes. Exchange of quarks $4$ and $5$ gives equal spatial integrals
within each summed group. The two pair coefficients therefore add
and multiply their common integral once.
The spin-independent scale is $C_{\rm CL}=C_0=(4/9)f_3R_3$.
Equation~\eqref{dec:sum} weights the prior and post amplitudes
by $1/2$ each.

\subsection{Open charm}

Table~\ref{dec:opentable} lists the coefficients for $F_{14}=(14)(325)$.
Exchanging quark labels $4$ and $5$ gives $F_{15}=(15)(324)$.
Each relabeled pair coefficient changes sign because the light pair
in $\Sigma_c^{(*)}$ is symmetric in spin and flavor and antisymmetric
in color.

The prior--post average contributes $1/2$, and the antisymmetric
final state gives the weights $(+1,-1)/\sqrt{2}$.
For each interaction $X$, the coefficients multiplying the spatial
integrals are
\begin{equation}
 \kappa^{(4)}_{ij,X}=\frac{K^{(4)}_{ij,X}}{2\sqrt{2}},\qquad
 \kappa^{(5)}_{ij,X}=-\frac{K^{(5)}_{ij,X}}{2\sqrt{2}}.
 \label{dec:weighted}
\end{equation}

\onecolumngrid
\begingroup
\setlength{\intextsep}{4pt}
\begin{PcAppendixTable}[\textwidth]
\caption{Open-charm color--flavor--spin coefficients for $F_{14}$ in
prior $(13,14,15,23,24,25)$ and post $(13,12,15,43,42,45)$ order.
For Coulomb and linear interactions the vector is
$a(1,-2,1,-1,2,-1)$, where $a=C_{\rm CL}=(2/9)f_4 R_4$.}
\label{dec:opentable}
\small
\setlength{\tabcolsep}{4pt}
\begin{ruledtabular}
\begin{tabular}{l c c l r l l}
$AB$ & $I$ & $J$ & $CD$ & $C_{\rm CL}$ & $\mathbf K_{\rm H}^{\rm pr}$ & $\mathbf K_{\rm H}^{\rm po}$\\
\hline
$\bar D\,\Sigma_c$ & $\frac{1}{2}$ & $\frac{1}{2}$ & $\bar D\,\Lambda_c$ & $0$ & $\frac{1}{24}\,(1,0,0,1,0,0)$ & $\frac{1}{24}\,(1,0,0,1,0,0)$\\
$\bar D\,\Sigma_c$ & $\frac{1}{2}$ & $\frac{1}{2}$ & $\bar D^*\,\Lambda_c$ & $- \frac{\sqrt{3}}{18}$ & $\frac{\sqrt{3}}{72}\,(2,2,-3,2,2,-3)$ & $\frac{\sqrt{3}}{72}\,(2,-6,-3,-2,2,1)$\\
$\bar D\,\Sigma_c^*$ & $\frac{1}{2}$ & $\frac{3}{2}$ & $\bar D^*\,\Lambda_c$ & $- \frac{\sqrt{3}}{18}$ & $\frac{\sqrt{3}}{72}\,(-1,2,-3,-1,2,-3)$ & $\frac{\sqrt{3}}{72}\,(-1,-6,-3,1,2,1)$\\
$\bar D^*\,\Sigma_c$ & $\frac{1}{2}$ & $\frac{1}{2}$ & $\bar D\,\Lambda_c$ & $- \frac{\sqrt{3}}{18}$ & $\frac{\sqrt{3}}{72}\,(-2,-6,1,2,2,-3)$ & $\frac{\sqrt{3}}{72}\,(-2,2,1,-2,2,1)$\\
$\bar D^*\,\Sigma_c$ & $\frac{1}{2}$ & $\frac{1}{2}$ & $\bar D^*\,\Lambda_c$ & $\frac{1}{9}$ & $\frac{1}{72}\,(-1,-4,-2,-1,-4,6)$ & $\frac{1}{72}\,(-1,-4,-2,7,-4,-2)$\\
$\bar D^*\,\Sigma_c$ & $\frac{1}{2}$ & $\frac{1}{2}$ & $\bar D\,\Sigma_c$ & $- \frac{\sqrt{3}}{27}$ & $\frac{\sqrt{3}}{216}\,(-1,-12,2,-1,4,2)$ & $\frac{\sqrt{3}}{216}\,(-1,4,2,-1,4,2)$\\
$\bar D^*\,\Sigma_c$ & $\frac{1}{2}$ & $\frac{3}{2}$ & $\bar D^*\,\Lambda_c$ & $- \frac{1}{18}$ & $\frac{1}{72}\,(-1,2,1,5,2,-3)$ & $\frac{1}{72}\,(-1,2,1,1,2,1)$\\
$\bar D^*\,\Sigma_c$ & $\frac{1}{2}$ & $\frac{3}{2}$ & $\bar D\,\Sigma_c^*$ & $\frac{\sqrt{3}}{54}$ & $\frac{\sqrt{3}}{216}\,(5,6,-1,-1,-2,-1)$ & $\frac{\sqrt{3}}{216}\,(5,-2,-1,5,-2,-1)$\\
$\bar D^*\,\Sigma_c^*$ & $\frac{1}{2}$ & $\frac{1}{2}$ & $\bar D\,\Lambda_c$ & $\frac{\sqrt{6}}{18}$ & $\frac{\sqrt{6}}{72}\,(-1,6,-1,1,-2,3)$ & $\frac{\sqrt{6}}{72}\,(-1,-2,-1,-1,-2,-1)$\\
$\bar D^*\,\Sigma_c^*$ & $\frac{1}{2}$ & $\frac{1}{2}$ & $\bar D^*\,\Lambda_c$ & $\frac{\sqrt{2}}{18}$ & $\frac{\sqrt{2}}{72}\,(-5,-2,-1,1,-2,3)$ & $\frac{\sqrt{2}}{72}\,(-5,-2,-1,-1,-2,-1)$\\
$\bar D^*\,\Sigma_c^*$ & $\frac{1}{2}$ & $\frac{1}{2}$ & $\bar D\,\Sigma_c$ & $- \frac{\sqrt{6}}{54}$ & $\frac{\sqrt{6}}{216}\,(1,-6,1,-5,2,1)$ & $\frac{\sqrt{6}}{216}\,(1,2,1,1,2,1)$\\
$\bar D^*\,\Sigma_c^*$ & $\frac{1}{2}$ & $\frac{1}{2}$ & $\bar D^*\,\Sigma_c$ & $- \frac{\sqrt{2}}{54}$ & $\frac{\sqrt{2}}{216}\,(-3,2,9,-5,2,1)$ & $\frac{\sqrt{2}}{216}\,(-3,2,9,1,2,1)$\\
$\bar D^*\,\Sigma_c^*$ & $\frac{1}{2}$ & $\frac{3}{2}$ & $\bar D^*\,\Lambda_c$ & $\frac{\sqrt{5}}{18}$ & $\frac{\sqrt{5}}{72}\,(1,-2,-1,1,-2,3)$ & $\frac{\sqrt{5}}{72}\,(1,-2,-1,-1,-2,-1)$\\
$\bar D^*\,\Sigma_c^*$ & $\frac{1}{2}$ & $\frac{3}{2}$ & $\bar D\,\Sigma_c^*$ & $- \frac{\sqrt{15}}{54}$ & $\frac{\sqrt{15}}{216}\,(1,-6,1,1,2,1)$ & $\frac{\sqrt{15}}{216}\,(1,2,1,1,2,1)$\\
$\bar D^*\,\Sigma_c^*$ & $\frac{1}{2}$ & $\frac{3}{2}$ & $\bar D^*\,\Sigma_c$ & $- \frac{\sqrt{5}}{54}$ & $\frac{\sqrt{5}}{216}\,(3,2,-3,-5,2,1)$ & $\frac{\sqrt{5}}{216}\,(3,2,-3,1,2,1)$\\
\hline
$\bar D^*\,\Sigma_c$ & $\frac{3}{2}$ & $\frac{1}{2}$ & $\bar D\,\Sigma_c$ & $\frac{2 \sqrt{3}}{27}$ & $\frac{\sqrt{3}}{108}\,(1,12,-2,1,-4,-2)$ & $\frac{\sqrt{3}}{108}\,(1,-4,-2,1,-4,-2)$\\
$\bar D^*\,\Sigma_c^*$ & $\frac{3}{2}$ & $\frac{1}{2}$ & $\bar D\,\Sigma_c$ & $\frac{\sqrt{6}}{27}$ & $\frac{\sqrt{6}}{108}\,(-1,6,-1,5,-2,-1)$ & $\frac{\sqrt{6}}{108}\,(-1,-2,-1,-1,-2,-1)$\\
$\bar D^*\,\Sigma_c^*$ & $\frac{3}{2}$ & $\frac{1}{2}$ & $\bar D^*\,\Sigma_c$ & $\frac{\sqrt{2}}{27}$ & $\frac{\sqrt{2}}{108}\,(3,-2,-9,5,-2,-1)$ & $\frac{\sqrt{2}}{108}\,(3,-2,-9,-1,-2,-1)$\\
$\bar D^*\,\Sigma_c^*$ & $\frac{3}{2}$ & $\frac{3}{2}$ & $\bar D\,\Sigma_c^*$ & $\frac{\sqrt{15}}{27}$ & $\frac{\sqrt{15}}{108}\,(-1,6,-1,-1,-2,-1)$ & $\frac{\sqrt{15}}{108}\,(-1,-2,-1,-1,-2,-1)$\\
$\bar D^*\,\Sigma_c^*$ & $\frac{3}{2}$ & $\frac{3}{2}$ & $\bar D^*\,\Sigma_c$ & $\frac{\sqrt{5}}{27}$ & $\frac{\sqrt{5}}{108}\,(-3,-2,3,5,-2,-1)$ & $\frac{\sqrt{5}}{108}\,(-3,-2,3,-1,-2,-1)$\\
\end{tabular}
\end{ruledtabular}
\end{PcAppendixTable}

\endgroup
\twocolumngrid

\nocite{*}

\bibliography{apssamp}

\end{document}